\documentclass[aps,prx,reprint,superscriptaddress,longbibliography,amsmath,amssymb]{revtex4-2}

\usepackage{graphicx}
\usepackage{xcolor}
\usepackage{soul}
\usepackage{amsmath,amssymb}
\usepackage{physics}
\usepackage{booktabs}
\usepackage{siunitx}
\usepackage{hyperref}
\usepackage{cleveref}
\hypersetup{hidelinks}

\begin{document}

\title{High-Q Diamond Bulk Acoustic Wave Resonators Coupled to Silicon-Vacancy Centers}

\author{Arianne Brooks}
\email[Contact author: ]{abrooks@phys.ethz.ch}
\affiliation{Laboratory for Solid State Physics, ETH Zürich, CH-8093 Zurich, Switzerland}
\author{Stefan Pfleging}
\affiliation{Laboratory for Solid State Physics, ETH Zürich, CH-8093 Zurich, Switzerland}
\author{Chris Adambukulam}
\affiliation{Laboratory for Solid State Physics, ETH Zürich, CH-8093 Zurich, Switzerland}
\author{Pietro Borghi}
\altaffiliation[Present address: ]{QuTech and Kavli Institute of Nanoscience, Delft University of Technology, 2600 GA Delft, The Netherlands}
\affiliation{Laboratory for Solid State Physics, ETH Zürich, CH-8093 Zurich, Switzerland}
\author{Andreo Crnjac}
\affiliation{Laboratory for Ion Beam Physics, ETH Zürich, CH-8093 Zurich, Switzerland}
\author{Oleksandr Pshyk}
\affiliation{Empa, Swiss Federal Laboratories for Materials Science and Technology, CH-8600 Dübendorf, Switzerland}
\author{Jyotish Patidar}
\altaffiliation[Present address: ]{Lam Research, 7521 PE Enschede, The Netherlands}
\affiliation{Empa, Swiss Federal Laboratories for Materials Science and Technology, CH-8600 Dübendorf, Switzerland}
\author{Sebastian Siol}
\affiliation{Empa, Swiss Federal Laboratories for Materials Science and Technology, CH-8600 Dübendorf, Switzerland}
\author{Yiwen Chu}
\affiliation{Laboratory for Solid State Physics, ETH Zürich, CH-8093 Zurich, Switzerland}

\date{\today}

\sethlcolor{yellow!25}
\begin{abstract}

Hybrid quantum systems aim to combine the advantages of different quantum platforms. The negatively charged silicon-vacancy (SiV) center in diamond is a particularly attractive candidate for incorporation into such hybrid devices. Its associated electronic and nuclear spins can act as long-lived quantum memories, and their optical transitions are compatible with nanophotonic structures. Furthermore, their exceptionally high strain susceptibility allows them to be coupled to mechanical modes that act as universal transducers between quantum systems.

Here, we demonstrate diamond high-overtone bulk acoustic resonators (HBARs) with – to the best of our knowledge – record-high mechanical quality factors ($Q$s), designed for coherent interaction with SiV centers. Using high-power impulse magnetron sputtering (HiPIMS), we grow aluminum nitride (AlN) on diamond as a low-loss piezoelectric transducer, maintaining intrinsic $Q$-factors above $10^7$ even after MeV ion implantation. We place SiV centers at the antinode of a 3\,GHz acoustic mode and, from phonon-induced sidebands on their optical transition, extract a zero-point longitudinal strain of up to $S_{\parallel}^{\mathrm{zpf}}=(6.52\pm0.15)\times10^{-13}$ at the SiV. These results establish diamond HBARs as a strain-mediated interface between color-centers and long-lived phonons that can, through piezoelectric coupling, be directly incorporated with  superconducting quantum circuits.

\end{abstract}


\maketitle

\section{Introduction}
Quantum technologies are now being developed on a wide range of physical platforms, each with their own strengths and weaknesses. For example, superconducting circuits offer fast, high-fidelity gates~\cite{kjaergaard2020superconducting}, solid-state spins, such as those of color centers in diamond, are highly coherent~\cite{awschalom2018quantum}, and optical photons are well-suited for long-distance transmission~\cite{kimble2008quantum}. Hybrid quantum systems aim to combine these platforms to exploit their respective advantages~\cite{clerk:2020} and create systems that are greater than the sum of their parts. 

One particularly promising hybrid approach is to interface a spin memory with a superconducting processor~\cite{neuman2021phononic}. However, the two interact weakly through microwave photons~\cite{wang2023single}. An alternative is to connect them using phonons. Phonons are natural components of solid-state hybrid devices because strain couples to a wide range of physical systems \cite{schutz2016universal}. For example, GHz-frequency phonons have been used for microwave to optical transduction~\cite{Mirhosseini:2020}, interfaced with superconducting circuits for quantum information processing~\cite{qiao2023splitting,Yang:2026}, and used to control the electronic and spin states of color centers in diamond~\cite{meesala2018strain,Maity:2020,McCullian:2024,Cornell:2026}. In the case of a spin-circuit interface, the superconducting circuit couples to an acoustic mode through a piezoelectric transducer~\cite{chu2017quantum,satzinger2018quantum}, and the spin couples to the same mode through the strain-susceptibility of its spin states \cite{meesala2018strain}. 

The negatively charged silicon-vacancy (SiV) center in diamond is well suited to provide the spin in such a hybrid device. Strain couples strongly to the orbital states of the SiV, and spin--orbit coupling transfers this susceptibility to its spin~\cite{meesala2018strain,sohn2018controlling}, whose coherence time reaches ${\sim}10$\,ms~\cite{sukachev2017silicon}. Surface acoustic waves (SAWs) have coherently driven single SiV spins~\cite{Maity:2020,Cornell:2026}. However, reaching strong spin--phonon coupling remains a challenge.

The performance of spin-phonon interfaces often faces a trade-off between coupling and loss. A spin and a phonon mode exchange an excitation coherently only if their coupling rate $g$ exceeds both the phonon decoherence rate $\kappa$ and the spin decoherence rate $\gamma$. The coupling is proportional to the strain that a single phonon produces at the spin, and this strain grows as the acoustic mode is confined to a smaller volume. SAW resonators and suspended nanostructures use this confinement to reach large coupling~\cite{Maity:2020,meesala2018strain,Cornell:2026}. However, smaller mode volumes can come at the cost of lower phonon coherence due to higher surface participation, clamping losses, and sensitivity to fabrication imperfections, in addition to lower spin coherence due to proximity to surfaces.

High-overtone bulk acoustic wave resonators (HBARs) sit at the opposite end of this trade-off~\cite{Gokhale:2020,Garcia:2026}. An HBAR has a large mode volume that reduces the single-phonon strain. However, it stores almost all of its acoustic energy in the bulk of a crystalline substrate, keeping the surface participation small, and achieves quality factors ($Q$-factors) above $10^7$ at GHz frequencies in sapphire~\cite{Garcia:2026}. Coupling to SiV centers, however, requires the HBAR itself to be made of diamond, the host crystal of the SiV. Diamond HBARs have so far reached $Q$-factors of only ${\sim}10^4$~\cite{sorokin2018application}, orders of magnitude below their sapphire counterparts.

Here, we demonstrate coupling between the high-$Q$ modes of a diamond HBAR and the optical transitions of deeply implanted SiV centers. This requires overcoming two challenges. First, driving few-gigahertz bulk acoustic modes electro-mechanically and eventually coupling them to superconducting circuits requires a thin piezoelectric film, roughly half an acoustic wavelength thick~\cite{Gokhale:2020}. We grow aluminum nitride (AlN) films with high crystallinity and low surface roughness, and obtain intrinsic Q-factors above $10^7$ at few-gigahertz frequencies, even after SiV implantation. Second, the first strain antinode of a 3~GHz acoustic mode lies about 1.5\,\textmu m below the diamond surface. We create SiV centers at this depth, far deeper than the hundreds of nanometers typically used in the field. We then measure phonon-induced sidebands on the SiV optical transitions and extract a zero-point fluctuation (ZPF) single-phonon strain of $S_{\parallel}^{\mathrm{zpf}}=(6.52\pm0.15)\times10^{-13}$ at the emitter. We then use these results to quantify device improvements that would enable strong spin-phonon coupling, thus taking a key step toward a phonon-mediated interface between spin memories and superconducting circuits.

\section{Diamond HBARs}
\label{sec:hbar}

\begin{figure}[t!]
\begin{center}
\includegraphics[trim={0 0 0 0},clip, width=1.0\columnwidth]{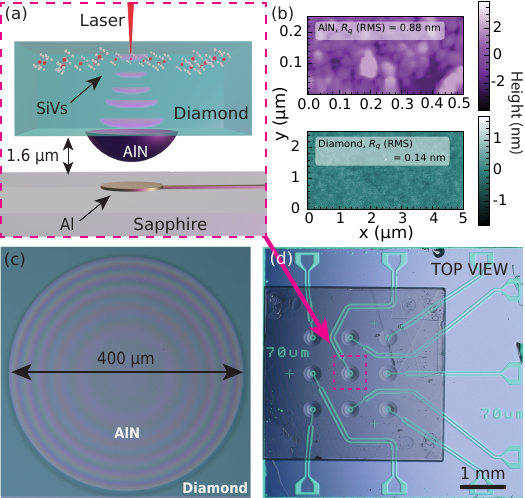}
\end{center}
\caption{\textbf{Device architecture and material properties.}
(a) Schematic of a single diamond high-overtone bulk acoustic wave resonator (HBAR) hosting implanted SiV centers, flip-chip bonded to a sapphire chip with aluminum coplanar-waveguide antennas. A laser is focused onto an SiV from the top.
(b) Atomic force microscopy height profiles of the AlN (purple) and diamond (green) surfaces.
(c) Close-up optical microscope image of the AlN dome on the diamond substrate (false-colored green).
(c) Optical microscope image of the assembled device: the diamond (false-colored purple) is flip-chip bonded to the metalized antennas on the sapphire substrate (false-colored green). Nine devices are fabricated onto one diamond chip. } 
\label{fig:device} 
\end{figure}

Our diamond HBAR is designed to enable both piezoelectric coupling to microwave circuits and strain coupling to SiVs within the same device, as sketched in Fig.~\ref{fig:device}(a). It consists of an approximately 1\,\textmu m thick convex AlN dome on a single-crystal $\langle 100 \rangle$ electronic grade diamond substrate that is approximately $L = 430\,$\textmu m thick. Si ions for SiV formation are implanted on the opposite face of the diamond from the AlN, which allows for simultaneous optical access to the SiVs and microwave access to the piezoelectric film.

The mechanical performance of the resonator, including its electromechanical coupling and $Q$-factor, depends crucially on the geometry and material quality of the transducer, including its interface with the substrate. The plano-convex geometry of the HBAR confines longitudinally polarized Laguerre-Gaussian phonon modes~\cite{chu2017quantum,Garcia:2026}. The piezoelectricity of the AlN transduces between electric and strain fields. Assuming a uniform electric field within the AlN, the electromechanical coupling is proportional to $\int_{\mathrm{AlN}}S_{zz}(\mathbf{r})\,\mathrm{d}^3\mathbf{r}$, where $S_{zz}(\mathbf{r})$ is the strain field of the acoustic mode. This is maximized when the transducer thickness equals an odd multiple of the acoustic half-wavelength, provided the transducer is acoustically impedance-matched to its substrate. This is, however, not the case for AlN on diamond.

The large acoustic impedance mismatch between the two materials redistributes the dynamic strain within the transducer, so the optimal thickness can no longer be inferred from the wavelength alone, but must be found through finite-element simulations. Aiming for maximized electromechanical coupling near 3\,GHz, which we choose to match the spin qubit frequency for moderate magnetic fields, we find an optimal AlN film thickness of $\sim1\,$\textmu m (see Section~I of the Supplemental Material). Due to uncertainties in the film-growth and fabrication process, we obtain an actual AlN thickness of 0.89 \textmu m.

 The large lattice mismatch between diamond and AlN also makes high-quality film growth a challenge. The AlN films are grown by synchronized high-power impulse magnetron sputtering (HiPIMS)~\cite{Patidar:2025}, which produces highly $c$-axis-oriented films with a rocking-curve FWHM of 2.4$^\circ$. Transmission electron microscopy of the diamond--AlN interface shows a smooth crystalline transition (see Section~II of the Supplemental Material). Atomic force microscopy of the two exposed surfaces (Fig.~\ref{fig:device}(b)) yields RMS roughnesses of 0.14\,nm for the diamond and 0.88\,nm for the processed AlN. Diffuse phonon scattering at rough boundaries is a known loss channel in HBARs~\cite{Garcia:2026}. Since surface scattering loss scales with the square of the RMS roughness and with the acoustic energy participation at the surface, the AlN surface contributes about two orders of magnitude more to this loss channel than the diamond surface and is predicted to limit the $Q$ to $\sim2\times10^7$.

Following the AlN thin film deposition, we fabricate the diamond HBAR devices, an example of which is shown in Fig.~\ref{fig:device}(c). The radius of curvature of the dome sets the transverse width of the phonon mode and is constrained from below by the cavity stability criterion and geometric losses (see Section~I of the Supplemental Material). From the measured dome radius of curvature, we obtain a fundamental Gaussian mode with strain amplitude $\propto e^{-r^2/2\sigma^2}$ and rms width $\sigma_0\approx40$\,\textmu m at 3\,GHz. We place nine domes onto one diamond plate as shown in Fig.~\ref{fig:device}(d). The acoustic modes are actuated and measured by coplanar waveguide (CPW) antennas on a sapphire substrate that is flip-chip bonded to the diamond with a separation of $\sim 700$\,nm between dome and antenna. Details of the fabrication and assembly are given in Section III of the Supplemental Material.

\begin{figure*}[t]
\includegraphics[trim={0 0 0 0},clip, width=2.0\columnwidth]{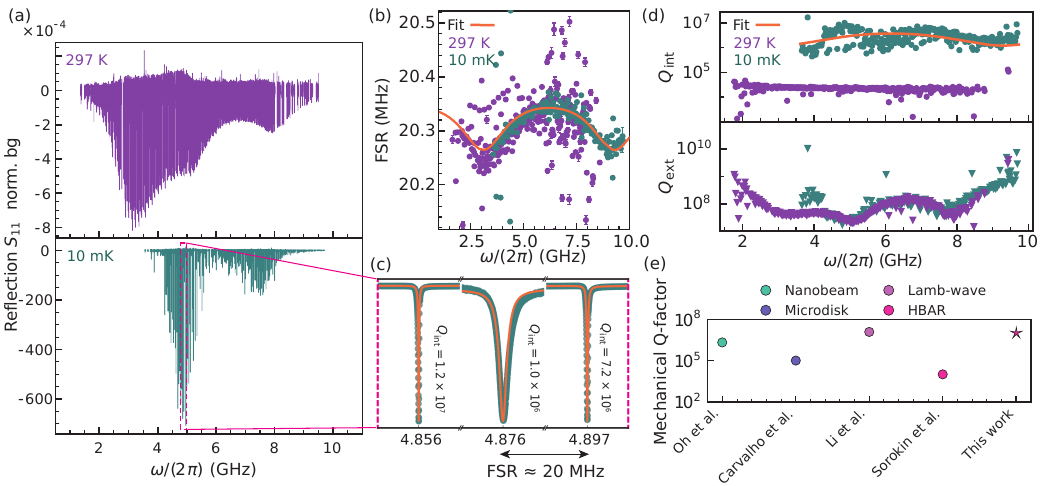}
\caption{\textbf{Diamond HBAR properties.}
(a) Normalized reflection spectrum $S_{11}$ measured at room temperature (purple) and at cryogenic temperature (green).
(b) Free spectral range (FSR) as a function of frequency (green) along with fit (orange) to the cryogenic data set.
(c) Magnified view of three adjacent phononic modes, with fits used to extract the quality factors $Q_\mathrm{int}$ and $Q_\mathrm{ext}$.
(d) Extracted $Q_\mathrm{int}$ (circles, top) and $Q_\mathrm{ext}$ (triangles, bottom) across the measured frequency range at 10 mK (green) and 297 K (purple). A fit to an energy participation model for $Q_\mathrm{int}$, consistent with the model in panel B, is shown by the orange line. 
(e) Comparison of the mechanical quality factors of this work with state-of-the-art diamond-based acoustic resonators in the few-GHz regime at cryogenic temperatures~\cite{oh2026spin, Carvalho:2025,Li:2024,sorokin2018application}.}
\label{fig:HBAR_performance}
\end{figure*}

We characterize the acoustic resonators by measuring the $S_{11}$ of the HBAR-coupled CPW antennas at both room temperature and 10\,mK in a dilution refrigerator (see Section IV of the Supplemental Material). In the following, we present data from one representative device. Figure ~\ref{fig:HBAR_performance}(a) shows the normalized broadband reflection spectrum of several hundred modes at 297\,K and 10\,mK. At mK temperatures, reduced acoustic dissipation results in the undercoupled acoustic resonances appearing with much higher contrast~\cite{Garcia:2026}. The lowest-frequency modes, visible at 297\,K, fall below the 4--12\,GHz bandwidth of the amplified cryogenic measurement chain used here and are therefore absent from the 10\,mK spectrum. A second cryogenic setup with optical access, which we use for the SiV measurements described later, extends this range down to 1\,GHz.

From the $S_{11}$ spectrum, we extract the acoustic properties of the resonator. Fig.~\ref{fig:HBAR_performance}(b) shows the FSR as a function of frequency. The impedance mismatch between the AlN and the diamond periodically modulates the FSR. Fitting to a model with two coupled acoustic media~\cite{Garcia:2026} yields an effective longitudinal sound velocity of $v_\mathrm{AlN} = \mathrm{(10990\pm 90)}$\,m/s in the transducer, in agreement with previous literature \cite{mcneil1993vibrational}.

Beyond the overall properties of the mode spectrum, the linewidths of individual resonances reveal the mechanical loss of the device. Figure ~\ref{fig:HBAR_performance}(c) shows a magnified view of three adjacent modes near 4.9\,GHz, separated by the FSR of approximately 20\,MHz, with fitted internal quality factors $Q_\mathrm{int}$ up to $1.16\times10^{7}$. Figure ~\ref{fig:HBAR_performance}(d) compiles the internal and external quality factors across the full measurement band at both temperatures. $Q_{\mathrm{int}}$ increases by roughly three orders of magnitude upon cooling, as thermally activated dissipation channels (most prominently phonon--phonon scattering) freeze out at millikelvin temperatures~\cite{braginskiui1985systems}. The same model used to fit Fig.~\ref{fig:HBAR_performance}(b) can be used to fit the 10 mK data in Fig.~\ref{fig:HBAR_performance}(d) by calculating the acoustic energy participation ratios in the AlN and diamond (see Section~I of the Supplemental Material) ~\cite{Garcia:2026}. From the fit, we obtain a bulk intrinsic loss of $Q_\mathrm{bulk,AlN}\approx8\times10^3$ for the AlN film. This is a lower bound, since the fit attributes all loss not explained by surface scattering to the film. We assume that the diamond bulk loss is negligible. However, we note that the fit underestimates the quality factors below ${\sim}6$\,GHz and does not capture the order-of-magnitude variation in $Q_\mathrm{int}$ between adjacent modes. This suggests that some other loss mechanism may actually dominate, so the mechanical $Q_\mathrm{int}$ estimates should be taken as lower bounds.

The extracted external quality factors $Q_\mathrm{ext}=\omega_{\mathrm{m}}/\kappa_\mathrm{ext}$ show that all measured modes are under-coupled ($Q_\mathrm{ext}>Q_\mathrm{int}$). $Q_\mathrm{ext}$ is approximately the same between room temperature and 10 mK, indicating that the electromechanical coupling, and in particular the piezoelectric constants of AlN, are largely temperature independent. We observe a relatively low $Q_\mathrm{ext}$ between 3 to 5\,GHz, consistent with the enhanced coupling targeted by the choice of AlN thickness. However, $Q_\mathrm{ext}$ varies between nominally identical devices, reflecting sensitivity to antenna alignment and dome shape (See Section I of the Supplemental Material).

Figure~\ref{fig:HBAR_performance}(e) places these results in the context of state-of-the-art few-GHz diamond mechanical resonators at cryogenic temperatures, spanning nanobeam, microdisk, Lamb-wave, and HBAR geometries~\cite{oh2026spin, Carvalho:2025,Li:2024,sorokin2018application}. Our devices reach intrinsic quality factors that are on par with the highest values reported for any GHz-frequency diamond mechanical resonator and, to our knowledge, are the highest reported for a diamond HBAR. Notably, this performance is achieved in a substrate containing a layer of SiV centers implanted at a target depth of 1.5\,\textmu m, a process known to introduce lattice damage and residual strain in the surrounding crystal~\cite{Khmelnitsky:2015,Lagomarsino2021}. Together, high quality factors and an emitter layer near a strain antinode enhance strain-mediated SiV--phonon coupling.

\section{Addressing SiVs at a strain antinode}
\begin{figure}[t!]
\begin{center}
\includegraphics[trim={0 0cm 0 0},clip, width=1.0\columnwidth]{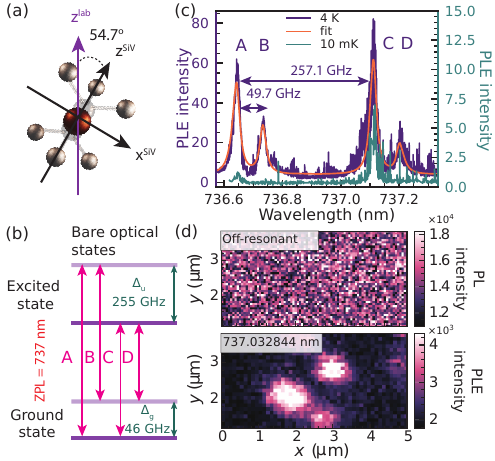}
\end{center}
\caption{ \textbf{SiV properties.} 
(a) Sketch of the SiV color center in diamond. The lab-frame z-axis (which is the [100] axis perpendicular to the diamond surface) is indicated at a $54.7^\circ$ angle to the internal SiV-frame with symmetry axis along $z^{\mathrm{SiV}}$. 
(b) SiV energy diagram with the ground and excited states, their orbital splittings $\Delta_{\mathrm{g}}$ and $\Delta_{\mathrm{u}}$, and the four optical transitions A--D. The diagram shows the unstrained case, where $\Delta_{\mathrm{g}}$ and $\Delta_{\mathrm{u}}$ equal the spin--orbit splittings $\lambda_{\mathrm{SO}}^{m}$.
(c) PLE spectrum from a single confocal spot showing emission from many SiVs at 4\,K (left axis) and 10\,mK (right axis). The orange line is a global fit to the 4\,K spectrum, in which the SiV ensemble has a Gaussian distribution of $E_g$ strain and a Lorentzian distribution of $A_{1g}$ strain. The 10\,mK spectrum is not fitted.  
(d) Top: Off-resonant PL confocal image of SiV ensemble. Bottom: Resonant confocal PLE image of the same area.}
\label{fig:SiV_properties}
\end{figure}

We now turn to the optical characterization of the implanted SiVs. The SiV center is sketched in Fig.~\ref{fig:SiV_properties}(a), and its energy diagram is shown in Fig.~\ref{fig:SiV_properties}(b). The two-fold degenerate ground and excited states result in a zero-phonon line (ZPL) consisting of four optical transitions (A--D) at $\sim$737~nm. The splittings indicated in the level diagram are those of an unstrained SiV, whose level structure is governed by spin--orbit coupling~\cite{Hepp:2014,meesala2018strain}. Strain at the defect, with tensor components $\varepsilon_{ij}$ in the internal coordinate frame of the SiV, perturbs the orbital states of the ground ($g$) and excited ($u$) manifolds. In the orbital basis $\{\ket{e_x}, \ket{e_y}\}$ of manifold $m \in \{g, u\}$, the combined spin--orbit and strain Hamiltonian reads,
\begin{equation}
    \begin{split}
        \mathcal{H}^{m}/\hbar =\;
        &-\frac{\lambda_{\mathrm{SO}}^{m}}{2}
        \begin{pmatrix} 0 & i \\ -i & 0 \end{pmatrix} \otimes \sigma_z \\[6pt]
        &+
        \begin{pmatrix}
        \epsilon_{A_{1g}}^{m} - \epsilon_{E_{gx}}^{m} & \epsilon_{E_{gy}}^{m} \\
        \epsilon_{E_{gy}}^{m} & \epsilon_{A_{1g}}^{m} + \epsilon_{E_{gx}}^{m}
        \end{pmatrix}
        \otimes \mathcal{I}_2,
    \end{split}
    \label{eq:hamiltonian}
\end{equation}
where $\lambda_{\mathrm{SO}}^{m}$ is the spin--orbit splitting of manifold $m$ and each $\epsilon_r^{m}$ is the component of the strain tensor that transforms according to the irreducible representation $r$ of the $D_{3d}$ point group of the defect. Diagonalizing Eq.~\eqref{eq:hamiltonian} gives the eigenenergies 
\begin{equation}
    E_\pm^{m}/\hbar = \epsilon_{A_{1g}}^{m} \pm \sqrt{(\lambda_{\mathrm{SO}}^{m}/2)^2 + (\epsilon_{E_{gx}}^{m})^2 + (\epsilon_{E_{gy}}^{m})^2},
    \label{eq:branches}
\end{equation}
which shows that $E_g$ strain increases the orbital splitting $(E_+^m-E_-^m)/\hbar$ of each manifold, denoted $\Delta_{\mathrm{g}}$ and $\Delta_{\mathrm{u}}$ for the ground and excited states, from the pure spin--orbit value $\lambda_{\mathrm{SO}}^{m}$, while $A_{1g}$ strain shifts the energy of each manifold as a whole.

An external magnetic field further lifts the two-fold spin degeneracy of each eigenstate of Eq.~\eqref{eq:hamiltonian}, forming a GHz frequency spin-qubit in the ground state. This qubit can be brought into resonance with an acoustic mode by tuning its frequency by at most FSR/2, which can be easily done by adjusting the applied field. However, maximizing coupling also requires the SiVs to be at a strain antinode, the first of which is 1.5~\textmu m below the diamond surface for a 3~GHz acoustic mode. SiV centers are conventionally created by Si implantation at energies of tens to hundreds of keV, yielding depths of only tens to hundreds of nanometers in a low-strain environment~\cite{Lagomarsino2021,Sipahigil:2016}. Positioning singly addressable emitters at our target depth is unusual for SiV formation. In this work, we implant $^{28}$Si$^+$ using an energy of 5 MeV. SRIM simulations of the implantation profile predict an emitter plane at a depth of $1.54^{+0.04}_{-0.07}$\,\textmu m, where the bounds indicate the straggle, matching the target antinode depth (see Section V of the Supplemental Material). Reaching the target depth required a high ion fluence, resulting in a dense emitter layer. We therefore first characterize the layer as an ensemble, which yields the static-strain distribution of the implanted SiVs.

Photoluminescence excitation (PLE) spectroscopy at 4~K (see Section~VI of the Supplemental Material) at a single position near the center of the acoustic mode reveals an SiV ensemble with four emission bands corresponding to the transitions A--D, as shown in Fig.~\ref{fig:SiV_properties}(c). The band separations give mean ground- and excited-state orbital splittings of 49.7\,GHz and 257.1\,GHz, only slightly above the unstrained spin--orbit splittings. Since only $E_g$ strain changes the orbital splittings (Eq.~\eqref{eq:branches}), this shows that, despite the lattice damage associated with MeV implantation~\cite{Khmelnitsky:2015,Lagomarsino2021}, the ensemble experiences only weak static $E_g$ strain. The splittings carry no information on the static $A_{1g}$ strain, which shifts all four transitions by the same amount. In this low-$E_g$-strain regime, spin--orbit coupling sets the orbital character of the ground-state spin qubit, which makes the spin susceptible to strain~\cite{meesala2018strain} and is the regime assumed in our estimate of the spin--phonon coupling in Section~V. Sharp peaks away from the main emission bands likely stem from individual, spectrally isolated SiVs under larger strain. We find that these individual transitions have linewidths between 100-300 MHz, close to the lifetime limited linewidth of 94 MHz, again indicating that the SiV properties are not significantly degraded by the energetic ion implantation. At 10\,mK, only transitions A and C remain, as the upper ground-state orbital branch is thermally depopulated. All data discussed below were taken at 10~mK.

Off-resonant confocal photoluminescence (PL) imaging over roughly one quarter of the acoustic mode cross-section shows nearly uniform ZPL emission as shown in Fig.~\ref{fig:SiV_properties}(d), indicative of a dense ensemble. Within the emission bands, many emitters are resonant with the laser at once, but emitters in the wings of the distribution can be excited selectively. Resonant imaging at 737.032844\,nm, in the wing of the C band, reveals isolated bright spots (Fig.~\ref{fig:SiV_properties}(d), bottom), consistent with individual spectrally resolved emitters, which we now use to probe the zero-point strain of the HBAR.

\section{Phonon-induced sideband scattering of SiV emission}
A key figure of merit of our hybrid device is the zero-point strain amplitude of an HBAR mode at the position of the SiV. Multiplied by a strain susceptibility, it directly gives the single-phonon coupling rate of the emitter to the acoustic mode and, ultimately, the achievable spin--phonon coupling. To quantify this zero-point strain, we investigate the effect of acoustic driving on the optical response of the SiVs. The optical transitions connect different orbital states, whose frequencies are affected by strain according to Eq.~\eqref{eq:branches}. We will first only consider the effect of an AC $A_{1g}$ strain, which dominates in the limit of zero DC strain (see Section~VIII of the Supplemental Material), and later analyze the effects of $E_g$ strain on our determination of the zero-point strain.

The shift of the ZPL frequency due to $A_{1g}$ strain for all four optical transitions is given by
\begin{equation}
    \Delta \omega
    = \epsilon_{A_{1g}}^{u} - \epsilon_{A_{1g}}^{g}
    \approx \left(t_{\parallel,u} - t_{\parallel,g}\right)\varepsilon_{zz}
    \equiv g_{A_{1g}}\, \varepsilon_{zz},
    \label{eq:zplshift}
\end{equation}
where $\varepsilon_{zz}$ is the strain along the SiV symmetry axis, $t_{\parallel,m}$ is the susceptibility of manifold $m$ to this axial strain, and $g_{A_{1g}}/2\pi = -1.7$\,PHz/strain~\cite{meesala2018strain}. We neglect the smaller contribution of transverse $A_{1g}$ strain (see Section~VIII of the Supplemental Material).

\begin{figure}[t!]
\begin{center}
\includegraphics[trim={0 0cm 0 0},clip, width=1.0\columnwidth]{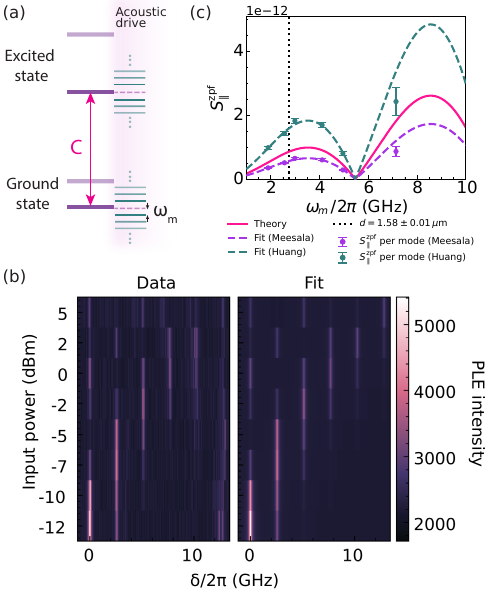}
\end{center}
\caption{\textbf{Opto-acoustic interaction.}
(a) Level diagram of the SiV C-transition under acoustic driving. The drive dresses each orbital state with phonon sidebands spaced by $\omega_{\mathrm{m}}$, modulating the optical transition. The pink arrow marks the C-transition addressed in (b) and (c).
(b) PLE spectra of a spectrally isolated C transition versus detuning $\delta$ from the carrier, under continuous driving of the mode at $\omega_{\mathrm{m}}/2\pi = 2.5668$\,GHz for input powers between $-12$ and $5$\,dBm (left), and the fit of Eq.~\eqref{eq:comb} with a single coupling slope $\beta$ for all powers (right).
(c) Zero-point strain $S_\parallel^{\mathrm{zpf}}$ for six acoustic modes, extracted using the $A_{1g}$ susceptibility of Meesala \textit{et al.}~\cite{meesala2018strain} (purple) and Huang \textit{et al.}~\cite{huang2026dissipation} (green), with fits of the HBAR strain to each data set (dashed lines). The pink line is the theoretical prediction from the HBAR geometry, which does not depend on the SiV susceptibility. The vertical dotted line marks the fitted SiV depth $d = (1.58\pm0.01)$ \textmu m. For the mode in (b), $S_\parallel^{\mathrm{zpf}} = (5.1\pm0.2)\times10^{-13}$ (\cite{meesala2018strain}) and $(1.43\pm0.06)\times10^{-12}$ (\cite{huang2026dissipation}). 
}
\label{fig:SiV-phonon_interaction}
\end{figure}

A driven acoustic mode therefore periodically modulates the transition frequency \cite{Maity:2020,Li:2024}. We describe the drive by the mean phonon occupation $\bar{n}$ of the mode. The axial strain $\varepsilon_{zz}$ at the emitter then oscillates at $\omega_{\mathrm{m}}$ with peak amplitude $2S_{A_{1g}}^{\mathrm{zpf}}\sqrt{\bar{n}}$, where $S_{A_{1g}}^{\mathrm{zpf}}$ is the zero-point strain amplitude. Using Eq.~\eqref{eq:zplshift}, the transition frequency oscillates with peak excursion
\begin{equation}
    \Delta \omega_{\mathrm{SiV}} = 2\,g_{A_{1g}}\, S_{A_{1g}}^{\mathrm{zpf}} \sqrt{\bar{n}}.
    \label{eq:excursion}
\end{equation}
This modulation creates sidebands of the optical transition spaced by $\omega_{\mathrm{m}}$, as indicated in Fig.~\ref{fig:SiV-phonon_interaction}(a). Therefore, we expect a PLE spectrum that appears as a symmetric comb of transitions, where the $k$th sideband  is detuned by $k\omega_{\mathrm{m}}$ from the carrier and has weight $J_k^2(x)$ \cite{teissier2014strain, chen2018orbital}. Here $x \equiv \Delta\omega_{\mathrm{SiV}}/\omega_{\mathrm{m}}$ is the modulation intensity.

Our measured PLE spectrum confirms this prediction. We first identify a transition that is spectrally isolated, since any neighboring transition within a few $\omega_{\mathrm{m}}$ of the probed line would contribute its own sidebands and obscure the spectrum. We therefore select a C transition lying several tens of GHz above the ensemble C peak. Next, we drive a single acoustic mode at $\omega_{\mathrm{m}}/(2\pi) = 2.5668$\,GHz continuously at input powers going into the dilution fridge $P_{\mathrm{in}}$ between $-12$ and $+5$\,dBm while recording PLE spectra over a $\delta/(2\pi)=15$\,GHz window on the high-frequency side of the carrier. We confirmed that the spectrum is symmetric with respect to the carrier, so a single-sided scan captures as much information as possible within the mode-hop-free tuning range of our laser.  With increasing drive power, sidebands emerge at multiples of $\omega_{\mathrm{m}}$, with intensities that follow a characteristic Bessel-function pattern, as shown in Fig.~\ref{fig:SiV-phonon_interaction}(b). We repeat this measurement for six acoustic modes between 1.90 and 7.12\,GHz and observe similar behavior.

In order to extract the zero-point strain from our data, we fit it to the model
\begin{equation}
    I(\delta, P_{\mathrm{in}}) \propto \sum_{k=-\infty}^{\infty}
    J_k^2\!\big(x(P_{\mathrm{in}})\big)\,
    \mathcal{L}_\Gamma\!\left(\delta - k\,\omega_{\mathrm{m}}\right),
\label{eq:comb}
\end{equation}
where $\delta$ is the detuning from the carrier. Since $x\propto\sqrt{\bar{n}}\propto \sqrt{P_{\mathrm{in}}}$, we can write $x(P_{\mathrm{in}}) = \beta\sqrt{P_{\mathrm{in}}}$, where $\beta$ is a constant that contains $S_{A_{1g}}^{\mathrm{zpf}}$ together with independently measured experimental parameters, and $\omega_{\mathrm{m}}$ is extracted from $S_{11}$ measurements. $\mathcal{L}_\Gamma$ is a Lorentzian with linewidth $\Gamma$, which we fix to be the measured linewidth of the transition without acoustic driving, $\Gamma/2\pi=241$ MHz. The full fit model including an overall amplitude scaling, constant background, and Bessel sum truncation is given in Section~VIII of the Supplemental Material.

The model of Eq.~\eqref{eq:comb} reproduces the full power series of Fig.~\ref{fig:SiV-phonon_interaction}(b) with a single value of $\beta$, confirming that the acoustic drive acts as a pure frequency modulation of the optical transition. We can then convert $\beta$ into the zero-point strain using the microwave response of the HBAR,
\begin{equation}
     S_{A_{1g}}^{\mathrm{zpf}} =
    \frac{\beta\,\omega_{\mathrm{m}}}{g_{A_{1g}}}
    \sqrt{\frac{\kappa_{\mathrm{tot}}^2\, \hbar\omega_{\mathrm{m}}}{16\,\kappa_{\mathrm{ext}}}}\;
    10^{\alpha/20},
    \label{eq:conversion}
\end{equation}
where $\kappa_{\mathrm{ext}}$ and $\kappa_{\mathrm{tot}}$ are the external and total linewidths of the driven mode, determined independently from $S_{11}$ measurements, and $\alpha$ is the one-way attenuation of the drive line in dB, calibrated from the $S_{11}$ background (see Section~VII of the Supplemental Material).

For the $\omega_{\mathrm{m}}/(2\pi)=2.5668$~GHz mode, we obtain $S_{A_{1g}}^{\mathrm{zpf}} = (1.70\pm0.07)\times10^{-13}$. This can be converted into $S_\parallel^{\mathrm{zpf}}$, the zero-point longitudinal strain along the $[001]$ HBAR axis at the position of the SiV, which can be compared to an analytical model of the HBAR mode's strain profile. Since the SiV axis makes the same angle with $[001]$ for all four possible SiV orientations, we find $S_\parallel^{\mathrm{zpf}} = S_{A_{1g}}^{\mathrm{zpf}}/\cos^2(54.7^\circ) = 3\, S_{A_{1g}}^{\mathrm{zpf}}=(5.1\pm0.2)\times10^{-13}$.

Repeating this analysis for all six modes yields the frequency dependence of the zero-point strain at the emitter (Fig.~\ref{fig:SiV-phonon_interaction}(c)), which illustrates two physical features of the HBAR modes. The first is the standing-wave profile of each mode. The free diamond surface is a strain node, so the strain experienced by an emitter at depth $d$ is proportional to $|\sin(\omega_{\mathrm{m}} d/v)|$. The second is the scaling of the zero-point strain at an antinode with frequency. Since the zero-point energy is $\hbar\omega_{\mathrm{m}}/2$, the zero-point strain scales as $\sqrt{\omega_{\mathrm{m}}}$. Furthermore, the transverse width of the Gaussian mode profile, acquired for a 3\,GHz mode through simulations (see Section I of Supplemental Material), decreases with frequency as $\sigma(\omega_{\mathrm{m}}) \propto 1/\sqrt{\omega_{\mathrm{m}}}$, further concentrating the strain. Together, these give an antinode strain that increases linearly with frequency. The magnitude of the zero-point strain is then:
\begin{equation}
    S_\parallel^{\mathrm{zpf,th}}(\omega_{\mathrm{m}}) =
    C\,\frac{1}{\sigma(\omega_{\mathrm{m}})}\sqrt{\frac{\hbar\omega_{\mathrm{m}}}{\pi\, c_{11} L}} \left|\sin\!\left(\frac{\omega_{\mathrm{m}} d}{v}\right)\right|,
    \label{eq:envelope}
\end{equation}
where $c_{11}$ is the longitudinal elastic modulus of diamond and $v$ is the longitudinal sound velocity. The fit thus has two free parameters: the emitter depth $d$ and a dimensionless amplitude $C$ relative to the ideal response ($C=1$, pink line in Fig.~\ref{fig:SiV-phonon_interaction}(c)). With the susceptibilities of Ref.~\cite{meesala2018strain}, the fit (purple dashed line in Fig.~\ref{fig:SiV-phonon_interaction}(c)) yields $C = 0.66$ and $d = (1.58 \pm 0.01)$\,\textmu m, an independent acoustic measurement of the implantation depth that is consistent with the SRIM estimate. The susceptibilities of Ref.~\cite{huang2026dissipation} give the same depth and $C = 1.85$ (green dashed line). At this depth, the SiV sits at the first strain antinode of an acoustic mode at $\omega_{\mathrm{m}}/2\pi = 2.74$\,GHz (dotted line in Fig.~\ref{fig:SiV-phonon_interaction}(c)). Because the antinode amplitude grows with frequency, the strain sampled by the SiV peaks above this frequency. Within the first modulation using \cite{meesala2018strain}, the fit reaches its maximum of $S_\parallel^{\mathrm{zpf}} = (6.52\pm0.15)\times10^{-13}$ at $\omega_{\mathrm{m}}/2\pi = 3.53$\,GHz. We use this value for estimating the spin--phonon coupling below. The largest measured value, $S_\parallel^{\mathrm{zpf}} = (6.49\pm0.26)\times10^{-13}$ at $\omega_{\mathrm{m}}/2\pi = 2.99$\,GHz, is close to this fitted maximum.

The extracted $S_\parallel^{\mathrm{zpf}}$ above has several systematic uncertainties. First, there is some disagreement in the literature on the value of $g_{A_{1g}}$. The susceptibilities of Ref.~\cite{huang2026dissipation} (in agreement with Ref.~\cite{kuruma2025controlling}) are smaller than those of Ref.~\cite{meesala2018strain} by a common factor of 0.356, which raises all extracted strains by a factor of 2.8 (green in Fig.~\ref{fig:SiV-phonon_interaction}(c)). Since the sidebands measure the product of susceptibility and strain, and the spin--phonon coupling estimated below scales with the same susceptibilities, this choice does not affect the estimate of spin-phonon coupling rates.

Another dominant uncertainty on the extracted $S_\parallel^{\mathrm{zpf}}$ for each mode is the microwave power reaching the CPW antenna. The uncertainty in the calibration of $\alpha$ grows with frequency, which is why the highest-frequency point in Fig.~\ref{fig:SiV-phonon_interaction}(c) has the largest error bar (see Section VII of the Supplemental Material).

Our analysis thus far also assumed that the drive modulates the transition only through $A_{1g}$ strain. However, for an emitter under static $E_g$ strain, the $E_g$ component of the AC drive also modulates the transition to first order. In Eq.~\eqref{eq:branches}, it adds to the static $E_g$ strain inside the square, and the resulting cross term is linear in the drive and proportional to the static $E_g$ strain. This contribution is not included in Eq.~\eqref{eq:conversion} and biases the extracted $S_\parallel^{\mathrm{zpf}}$ by an amount that depends on the unknown static $E_g$ strain at the emitter (see Section~IX of the Supplemental Material). This bias alone could account for the factor $C$ obtained with the susceptibilities of Ref.~\cite{meesala2018strain} (see Section~VIII of the Supplemental Material). In addition, a lateral offset of the emitter from the mode axis by up to 5\,\textmu m, our estimated positioning error, reduces the strain by up to 2\%, and is thus a negligible effect.

Finally, deviations of our device from the ideal HBAR geometry due to fabrication imperfections may also distort the strain profile. Overall, our extracted strain values agree with the theoretical prediction to within a factor of 2, above or below depending on the choice of susceptibilities, which is consistent with the systematic uncertainties discussed above.

\section{Discussion}
Our experimental results demonstrate the key ingredients of a strain-mediated SiV-phonon interface, and allow us to estimate the feasibility of coherent coupling between a phonon mode and the spin qubit. In the strong spin-phonon coupling regime, a coherent state swap of duration $\pi/2g_{\mathrm{s,m}}$ is faster than both the phonon and the spin decoherence timescales, which requires $g_{\mathrm{s,m}} > \kappa_{\mathrm{m}}, \gamma_{\mathrm{s}}$, with $\kappa_{\mathrm{m}}$ and $\gamma_{\mathrm{s}}$ being the linewidths of the two systems \cite{wang2020coupling}. At $Q = 10^{7}$, the resonator linewidth of an $\omega_{\mathrm{m}}/2\pi = 3.53$\,GHz mode is $\kappa_{\mathrm{m}}/2\pi = \omega_{\mathrm{m}}/(2\pi Q) \approx 350$\,Hz, while the dynamically decoupled coherence $T_2 \approx 10$\,ms reported for the SiV spin qubit~\cite{sukachev2017silicon} corresponds to a spin linewidth $\gamma_{\mathrm{s}}/2\pi = 1/(\pi T_2) \approx 32$\,Hz, an order of magnitude below $\kappa_{\mathrm{m}}$. Recent proposals suggest that these dynamically decoupled coherence times can be maintained during Jaynes-Cummings type interactions with only a factor of 2 reduction in coupling strength \cite{arrazola:2025}. The phonon lifetime is thus the limiting timescale, and the swap condition reduces to $g_{\mathrm{s,m}} > \kappa_{\mathrm{m}}$. With $S_\parallel^{\mathrm{zpf}} = 6.52\times10^{-13}$, the $A_{1g}$ orbital coupling is $|g_{A_{1g}}|\,S_\parallel^{\mathrm{zpf}}/3 \approx 2\pi\times0.37$\,kHz, comparable to $\kappa_{\mathrm{m}}$. However, the phonon drives the spin qubit only through $E_g$ strain, and only to the extent that a transverse magnetic field mixes spin and orbital states \cite{meesala2018strain}. This reduces the spin--phonon coupling to $g_{\mathrm{s,m}}/2\pi \approx 0.17$\,kHz, assuming a magnetic field at $45^\circ$ to the SiV axis that tunes the spin qubit to 3.53\,GHz (see Section X of the Supplemental Material), corresponding to $g_{\mathrm{s,m}}/\kappa_{\mathrm{m}} \approx 0.47$. The cooperativity, defined with the coherence decay rates $\kappa_{\mathrm{m}}/2$ and $1/T_2$ of the two systems, would be $\mathcal{C} = 2g_{\mathrm{s,m}}^{2}T_2/\kappa_{\mathrm{m}} \approx 10$, assuming our yet-unmeasured spin coherence values reproduce literature values. 

This cooperativity exceeds unity, but reaching strong coupling requires a $\sim2.1$-fold increase in $g_{\mathrm{s,m}}/\kappa_{\mathrm{m}}$. Since $\kappa_{\mathrm{m}} \propto 1/Q$ and $g_{\mathrm{s,m}} \propto S_\parallel^{\mathrm{zpf,th}}$, this ratio scales as
\begin{equation}
  \frac{g_{\mathrm{s,m}}}{\kappa_{\mathrm{m}}} \propto \frac{Q}{\sigma\sqrt{L}},
\end{equation}
where each factor offers a route to improvement, within the trade-offs set by the cavity stability criterion (see Section I of the Supplemental Material). Although our loss model does not fully agree with the measured frequency dependence of $Q_\mathrm{int}$ (Sec.~\ref{sec:hbar}), the piezoelectric film often limits the $Q$ of HBARs~\cite{Garcia:2026,Patidar:2025}, and the roughness of our AlN surface alone imposes a limit close to our measured values. A film of higher crystallinity and lower roughness is therefore a likely route to higher $Q$. For example, $Q \approx 2.1\times10^{7}$ alone would reach $g_{\mathrm{s,m}} \approx \kappa_{\mathrm{m}}$. A modest reduction in the mode volume by decreasing the mode width $\sigma$ or using a thinner substrate would also suffice. Finally, the experimental uncertainty of a few percent on $S_\parallel^{\mathrm{zpf}}$ is small compared with the factor of ${\sim}2.8$ between the reported SiV strain susceptibilities~\cite{meesala2018strain,huang2026dissipation}. Since $g_{\mathrm{s,m}}$ is insensitive to this spread, our estimate of the necessary improvement in device parameters is robust.

\section{Conclusion}
We have demonstrated coupling between the high-$Q$ modes of a diamond HBAR and the optical transitions of SiV centers implanted near a strain antinode. Our results show that HiPIMS-grown AlN with high crystallinity provides a low-loss piezoelectric transducer, and the resonator reaches intrinsic Q-factors above $10^{7}$ at few-gigahertz frequencies. This is three orders of magnitude above previous diamond HBARs~\cite{sorokin2018application} and on par with the best diamond mechanical resonators of any geometry in the few-GHz range. Furthermore, we demonstrate the surprising result that ensembles of SiVs implanted at $1.58$\,\textmu m depth can have low static strain on average, and individually addressable emitters in the tails of the transition distribution can be addressed spectrally. On a spectrally isolated SiV, we resolve phonon-induced optical sidebands, from which we extract a frequency-dependent zero-point strain at the emitter that matches well with independent theoretical predictions of the HBAR strain distribution. These results show that we have a good understanding of the working principles of this novel hybrid quantum device and provide a solid foundation for future developments.

Our current device parameters are estimated to be well within an order of magnitude of achieving strong spin-phonon coupling. In addition to the device improvements mentioned above, demonstrating strong coupling requires several additional steps. First, the dense ensemble in this device constrained us toward using relatively high-strain SiVs to achieve spectral isolation, which is detrimental to spin-phonon coupling. We will therefore explore different implantation parameters to achieve spatially resolvable SiVs at the strain antinode. Second, we will experimentally investigate proposed dynamical decoupling sequences that are compatible with spin-phonon coupling \cite{arrazola:2025} and verify the coherence of the spin qubits.

Looking further ahead, because the same piezoelectric transducer that we used to classically drive the acoustic mode can also be used for coupling to superconducting circuits~\cite{chu2017quantum}, our results demonstrate a promising route toward integrating optically-addressable, long-lived spin memories with superconducting quantum processors.

\begin{acknowledgements}
We thank Jan Rhensius for valuable discussions on diamond processing, Laura A. Völker for guidance regarding the optical setups, Patrick Scheidegger for assistance with measurement software, and Peng Zeng for assistance with the interpretation of the (S)TEM images. We furthermore thank Srujan Meesala and Benjamin Pingault for valuable discussions. We also thank Ananya Amitabh and Gabriel Gysin for their contributions to our understanding of the properties and dynamics of the diamond HBAR and Dominique Wanningen for her contribution to implementing the low-temperature confocal scanning microscope. This work was supported by Project No. CRSII–222812 from the Swiss National Science Foundation (SNSF), and furthermore by the Swiss National Science Foundation (SNSF) under the Weave/Lead Agency scheme (grant no. 10004645). 
\end{acknowledgements}

\bigskip
A.B. and Y.C. conceived and planned the experiments. A.B., S.P., and C.A. built the
experimental setup, fabricated the devices, and acquired the data. P.B. designed the
microwave circuits and printed circuit boards. A.B. analyzed the data and derived the
theoretical models. A.C. performed the Si ion implantation. O.P., J.P., and S.S. grew
the AlN films on diamond by HiPIMS. Y.C. supervised the work. A.B. and Y.C. wrote the
manuscript with input from all authors.

\section*{Data Availability}
The data that support the findings of this article will be openly available

\bibliographystyle{apsrev4-2}
\bibliography{bib_dHBAR_SiV}

\clearpage
\onecolumngrid  

\begin{center}
\textbf{\large Supplemental Material}
\end{center}

\setcounter{section}{0}
\setcounter{figure}{0}
\setcounter{table}{0}
\setcounter{equation}{0}
\renewcommand{\thefigure}{S\arabic{figure}}
\renewcommand{\thetable}{S\arabic{table}}
\renewcommand{\theequation}{S\arabic{equation}}
\def\theHsection{S\arabic{section}}
\def\theHfigure{S\arabic{figure}}
\def\theHtable{S\arabic{table}}
\def\theHequation{S\arabic{equation}}

\section{Diamond HBAR simulations}
\label{app:comsol}

\subsection{Transducer thickness and acoustic impedance mismatch}

In order to be compatible with future spin-coupling experiments, we focus on acoustic modes around $3\,$GHz in this work. In a simple model that does not account for a difference in acoustic impedance $Z=\rho v$ between film and substrate, maximal electromechanical coupling is obtained when the piezoelectric film is half an acoustic wavelength thick, $d=\pi v_\mathrm{AlN}/\omega$, which gives $d\approx1.8$\textmu m at $\omega/2\pi=3\,$GHz. For AlN on diamond, however, the impedance mismatch is large ($Z_\mathrm{AlN}/Z_\mathrm{dia}=0.59$) so this simple criterion may not hold. We therefore solve a two-dimensional piezoelectric eigenfrequency problem in COMSOL (Solid Mechanics and Electrostatics) for an AlN film of thickness $d=0.89$\textmu m on top of a diamond substrate of thickness $L=100$\textmu m. The substrate is thinner than in our actual device, which is $430$\textmu m thick, in order to keep the computation tractable. This changes the mode spacing and the overall scale of the participation, but not the frequency dependence, which is set by the film. The simulated film thickness corresponds to the measured value for the device studied here. However, we note that thickness variations of the deposited film across the sample lead to slightly different AlN thicknesses between devices on the same chip. We use $(\rho,v)=(3300\,\mathrm{kg/m^3},\,10871\,\mathrm{m/s})$ for AlN and $(3515\,\mathrm{kg/m^3},\,17520\,\mathrm{m/s})$ for diamond, with longitudinal stiffness $c=\rho v^2$. These simulations predate the device characterization, so the AlN velocity differs slightly from the value fitted in the main text. However, small changes in material parameters only shift the curves slightly in frequency and do not change the conclusions drawn here. The mode frequency is taken as the real part of the simulated eigenfrequency, $\omega/2\pi$. Because the simulation is two-dimensional, all integrals below are taken over the cross-section of the respective region, i.e. per unit length.

\begin{figure}[h!]
\centering
\includegraphics[width=0.65\textwidth]{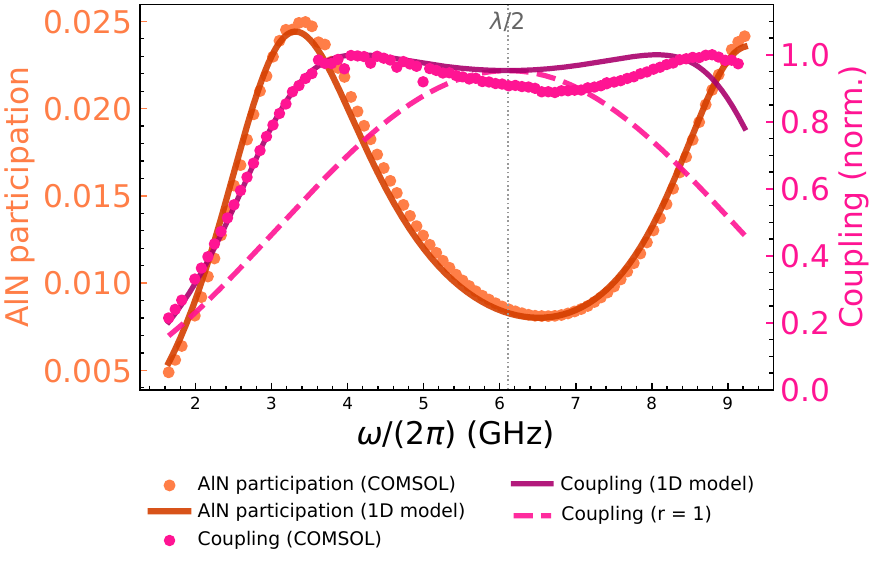}
\caption{\textbf{Aluminum nitride and effect on coupling.} Two-dimensional COMSOL simulation of an AlN film ($d=0.89$\textmu m) on a diamond substrate of thickness $L=100$\textmu m with each mode plotted at its eigenfrequency $\omega/2\pi$. Left axis (orange): fraction of the strain energy stored in the AlN film. Dots are computed from the simulated strain fields (Eq.~\eqref{eq:P_AlN}), and the line is the one-dimensional model [Eq.~\eqref{eq:P_1D}] with the same $L$. Right axis (pink): electromechanical coupling, given by the net elongation of the film per unit displacement amplitude in the diamond. Unlike the participation, it is shown normalized. Dots are computed from the simulated strain fields (Eq.~\eqref{eq:eta_sim}) and normalized to their maximum. The purple line is the one-dimensional model for AlN on diamond (Eq.~\eqref{eq:eta_1D}, $r=0.59$). The dashed line is the same model without impedance mismatch ($r=1$), which reduces to $\sin^2(\omega d/2v_\mathrm{AlN})$. Both lines are normalized to the maximum of the purple line. The dotted vertical line marks the frequency at which the film is half a wavelength thick, $\omega/2\pi=v_\mathrm{AlN}/2d=6.1\,$GHz. }
\label{fig:AlN_participation_coupling}
\end{figure}

\textbf{AlN participation:} The piezoelectric drive and part of the acoustic loss both originate in the AlN film, so a first measure of how strongly a mode is affected by the film is how much of its energy is stored there. The longitudinal strain energy stored in the region $X\in\{\mathrm{AlN},\mathrm{diamond}\}$ is
\begin{equation}
    U_X = \tfrac{1}{2}\,c_X\int_X S_{zz}^2\,\mathrm{d}A ,
\end{equation}
where $S_{zz}$ is the longitudinal strain. The participation of the AlN is the fraction of the strain energy stored in the film,
\begin{equation}
    P_\mathrm{AlN}=\frac{U_\mathrm{AlN}}{U_\mathrm{AlN}+U_\mathrm{diamond}} .
    \label{eq:P_AlN}
\end{equation}
$P_\mathrm{AlN}$ can be calculated using the fields generated by the COMSOL simulation or a one-dimensional model that considers the AlN and diamond as two sections of acoustic media with different impedances \cite{Garcia:2026}. In this model, a longitudinal standing wave extends over an AlN layer of thickness $d$ and a diamond layer of thickness $L$, with stress-free outer surfaces and continuous displacement and stress at the interface. For $L$ much larger than the acoustic wavelength, this gives
\begin{equation}
    P_\mathrm{AlN}=\frac{\rho_\mathrm{AlN}B^2F}{\rho_\mathrm{dia}L/2+\rho_\mathrm{AlN}B^2F},
    \qquad
    B^2=\frac{1}{\cos^2 kd+r^2\sin^2 kd},
    \qquad
    F=\frac{d}{2}\left(1-\frac{\sin 2kd}{2kd}\right),
    \label{eq:P_1D}
\end{equation}
with $k=\omega/v_\mathrm{AlN}$ and $r=Z_\mathrm{AlN}/Z_\mathrm{dia}$. Here $B$ is the amplitude of the standing wave in the film relative to that in the diamond. The simulated participation from COMSOL (orange dots in Fig.~\ref{fig:AlN_participation_coupling}) agrees with this expression (orange line). It is largest at $3.3\,$GHz, where $B$ reaches its maximum of $1/r$, and smallest at $6.5\,$GHz, close to the half-wavelength frequency.

In a standing wave, the energy in the film alternates between motion (kinetic) and stretching (strain). The piezoelectric coupling acts only through strain, so here we count only the strain energy, which gives the factor $F$ in Eq.~\eqref{eq:P_1D}. On the other hand, the loss model in Fig. 2D uses the fraction of the total energy stored in the film,
\begin{equation}
    P_\mathrm{AlN}^\mathrm{tot}=\frac{\rho_\mathrm{AlN}\,d\,B^2}{\rho_\mathrm{AlN}\,d\,B^2+\rho_\mathrm{dia}L} .
    \label{eq:P_1D_tot}
\end{equation}
Because this expression depends on frequency through $B$ alone, it peaks where the film moves most relative to the diamond, i.e. when the film is a quarter wavelength thick ($3.1\,$GHz).

\textbf{Electromechanical coupling:} A uniform electric field across the film drives a mode with a force proportional to the net strain in the film, $\int_\mathrm{AlN} S_{zz}\,\mathrm{d}A$. The COMSOL simulations returns each mode with an arbitrary amplitude. To make the modes comparable, we normalize the elongation to the displacement amplitude $u_0$ of the standing wave in the diamond. The film holds less than $3\%$ of the strain energy, so to a good approximation the total strain energy of a mode is $U_\mathrm{AlN}+U_\mathrm{diamond}\propto\omega^2u_0^2$. We therefore compute
\begin{equation}
    \eta=\frac{\omega\left|\int_\mathrm{AlN} S_{zz}\,\mathrm{d}A\right|}{\sqrt{U_\mathrm{AlN}+U_\mathrm{diamond}}}
    \;\propto\;\frac{\left|\int_\mathrm{AlN} S_{zz}\,\mathrm{d}A\right|}{u_0}.
    \label{eq:eta_sim}
\end{equation}
as a quantity that is proportional to the electromechanical coupling. In the one-dimensional model, it is given by
\begin{equation}
    \eta\propto B\,\sin^2(kd/2) ,
    \label{eq:eta_1D}
\end{equation}
which, as shown in Fig.~\ref{fig:AlN_participation_coupling}, agrees with the simulation. Without impedance mismatch, $r=1$ and $B=1$, so $\eta\propto\sin^2(\omega d/2v_\mathrm{AlN})$ (dashed line in Fig.~\ref{fig:AlN_participation_coupling}). This is a sinusoid that peaks when the film is half a wavelength thick, at $6.1\,$GHz, which is the simple criterion described above.

With the impedance mismatch, the film moves with a larger amplitude than the diamond ($B>1$) at all frequencies except the half-wavelength frequency, where $B=1$ and the two curves coincide. For our $0.89$~\textmu m film, both the participation and the coupling are therefore large around 3-4\,GHz. We use this as a heuristic design guide, not as a quantitative prediction.

\begin{figure}[h!]
\centering
\includegraphics[width=0.6\textwidth]{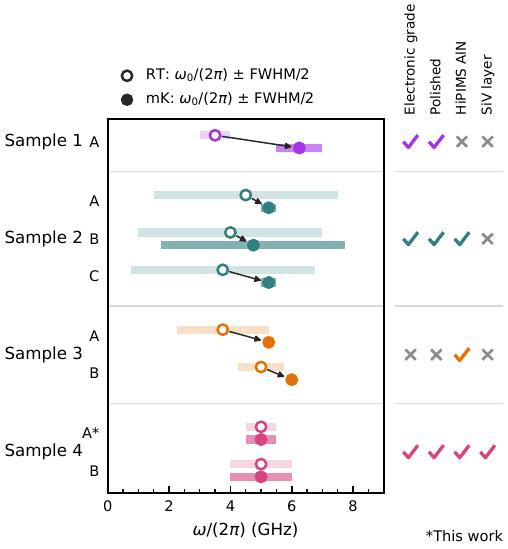}
\caption{\textbf{Experimental coupling.} Frequency band of maximum transducer coupling for nominally identical diamond HBARs on four diamond plates, measured at room temperature (RT, open markers, light bands) and at millikelvin temperature (mK, filled markers, dark bands). For each device, the marker gives the center frequency of maximum coupling, $\omega_0/2\pi$, and the band spans $\omega_0/2\pi \pm \mathrm{FWHM}/2$, where FWHM is the full width at half maximum of the coupling envelope. Arrows indicate the shift of $\omega_0/2\pi$ between RT and mK. Letters denote different devices on the same plate. The table on the right lists the properties of each plate: electronic-grade diamond, polished surface, AlN deposited by HiPIMS (as opposed to RF sputtering), and an implanted SiV layer. $\omega_0/2\pi$ and FWHM were estimated from the envelope of the external coupling rate $\kappa_\mathrm{ex}$ across the HBAR modes. *Device used in this work.}
\label{fig:Experimental_coupling}
\end{figure}
\noindent In practice, the measured coupling does not follow these simulations, and nominally identical devices differ strongly from each other. Figure~\ref{fig:Experimental_coupling} shows the frequency band of maximum coupling for eight devices on four diamond plates, measured at room temperature and at millikelvin temperature. Across all eight devices, the center frequency $\omega_0/2\pi$ at millikelvin temperature ranges from $4.7$ to $6.3\,$GHz, which is above the $3$--$4\,$GHz range where the simulations predict strong coupling. The FWHM ranges from about $0.5$ to $6\,$GHz, and devices on the same plate also differ. On cooling from room temperature, $\omega_0/2\pi$ increases by up to $3\,$GHz for the devices on Samples~1--3 but does not change for either device on Sample~4. These results suggest that there are additional factors that determine the electromechanical coupling, possibly related to detailed materials properties and device geometries, that require further investigation.

\subsection{Beam Propagation Simulations}
\label{sec:beamprop}

\begin{figure}[h]
\centering
\includegraphics{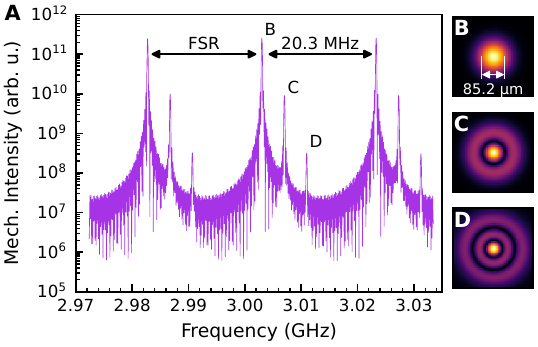}
\caption{\textbf{Beam propagation simulations.} A) Simulated HBAR spectrum. B-D) Transverse mode amplitude profiles of the modes indicated in A). The Laguerre-Gaussian fundamental mode (LG00) is shown in B) with its $1/e$ beam diameter indicated. The modes in C) and D) are higher order LG01 and LG02 Laguerre-Gaussian modes, respectively.}
\label{fig:beamprop}
\end{figure}

To determine the shape, free spectral range (FSR), geometric stability, and clamping losses of acoustic modes in the HBAR, we perform numerical beam propagation simulations using the method described in detail in Ref.~\cite{Renninger:2018}, on a geometry that equals the device used in the main text. Section~\ref{sec:dhbar_fab} lists the geometrical measures of our devices. In essence, the cavity response is simulated by propagating an arbitrary input displacement field of a certain frequency for a set number of round-trips through the resonator geometry. At a resonance, the acoustic field amplitude constructively interferes. For all other frequencies destructive interference occurs. Therefore, from the resulting fields after many round-trips, we can determine the resonance frequencies and mode profiles of the resonator geometry for a given input field.

In Fig.~\ref{fig:beamprop}, we plot the simulated acoustic intensity for different input field frequencies. We note a three-peak structure which repeats at intervals separated by $\sim 20.3$~MHz. In Fig.~\ref{fig:beamprop}B-D, we plot the mode profile -- specifically, the displacement amplitude -- and observe Laguerre-Gaussian modes as expected for a geometrically stable plano-concave geometry. The mode with the largest intensity has a Gaussian transverse profile and corresponds to the fundamental mode. A Gaussian fit to its displacement amplitude, $\propto e^{-r^2/2\sigma^2}$, gives a beam waist of $\sigma_0 = 42~$\textmu m at 3 GHz. Additionally, from the spacing between these fundamental modes, we determine that the HBAR FSR is $\sim 20.3$~MHz. 

It should be noted that presence and intensity of the modes in the simulation depend on the shape of the input field prior to propagation. In the case of the simulation in Fig.~\ref{fig:beamprop}, a Gaussian input field with a slightly mismatched beam diameter is chosen largely for illustrative purposes. In the experiment, the circular CPW antenna is roughly matched in diameter to the Gaussian beam waist, and the misalignment to the dome is small. Therefore, we expect the fundamental mode to be predominantly excited.

\subsection{Mode normalization and zero-point strain}
\label{sec:zpf_strain}

We now derive the predicted zero-point strain $S_\parallel^{\mathrm{zpf,th}}$ used in Eq.~(7) of the main text, given the results of the simulations above. The zero-point strain is the standard deviation of the strain fluctuations of the mode in its quantum ground state. We model the fundamental acoustic mode as a standing wave in the diamond plate. The standing wave has the wavenumber
\begin{equation}
    k_{\mathrm m}=\frac{\omega_{\mathrm m}}{v}=\omega_{\mathrm m}\sqrt{\frac{\rho}{c_{11}}},
    \label{eq:km}
\end{equation}
where $\omega_{\mathrm m}$ is the angular frequency of the mode, $\rho$ is the density of diamond, $v$ is the longitudinal sound velocity of diamond along $[001]$, and $c_{11}$ is the longitudinal elastic modulus of diamond along $[001]$.

The lateral width of the mode depends on the shape of the dome and on the frequency. The mode waist is at the flat surface, where the SiVs are. There, its displacement amplitude falls off with the distance $r$ from the mode axis as $e^{-r^2/2\sigma^2}$, where $\sigma$ is the rms width. For a fixed dome shape, $\sigma^2$ is proportional to the acoustic wavelength $2\pi/k_{\mathrm m}$, so that
\begin{equation}
    \sigma(\omega_{\mathrm m})=\sigma_0\sqrt{\frac{2\pi\times3\,\mathrm{GHz}}{\omega_{\mathrm m}}} ,
    \label{eq:sigma_omega}
\end{equation}
where $\sigma_0$ is the width at $3\,$GHz given in the previous section. 

We write the displacement along $[001]$ as
\begin{equation}
    u(\mathbf r,t)=\sqrt{\frac{\hbar}{2\rho\omega_{\mathrm m}}}\,f(\mathbf r)\,\hat a+\mathrm{H.c.},
    \qquad
    f(\mathbf r)=\sqrt{\frac{2}{\pi\sigma^2L}}\,e^{-r^2/2\sigma^2}\cos(k_{\mathrm m}z),
    \label{eq:mode_function}
\end{equation}
where $\hat a$ is the phonon annihilation operator, $z$ is the depth below the flat surface, and $f$ is normalized such that $\int|f|^2\,\mathrm dV=1$. The strain $\partial u/\partial z$ is proportional to $\sin(k_{\mathrm m}z)$. It vanishes at the stress-free surface and is largest at the antinodes, where $|\sin(k_{\mathrm m}z)|=1$. For an SiV on the mode axis at depth $d$, the predicted magnitude of the zero-point strain is
\begin{equation}
    S_\parallel^{\mathrm{zpf,th}}(\omega_{\mathrm m})
    =\frac{1}{\sigma(\omega_{\mathrm m})}\sqrt{\frac{\hbar\omega_{\mathrm m}}{\pi c_{11}L}}\,\bigl|\sin(k_{\mathrm m}d)\bigr| ,
    \label{eq:S_th}
\end{equation}
shown as the pink line in Fig.~4C of the main text. 

\section{Material properties}
High Q HBARs require smooth material interfaces, as rough surfaces scatter phonons and result in loss. Here, we quantify the quality of the materials by looking at the diamond surface preparation, the AlN growth, and the material interface between the diamond and AlN, using atomic-force microscopy (AFM), x-ray diffraction (XRD), and scanning transmission electron microscopy (STEM). 

\subsection{Diamond surface preparation}
\label{sec:diamond_surface_preperation}
\begin{figure}[h!]
\centering
\includegraphics[width=1.0\textwidth]{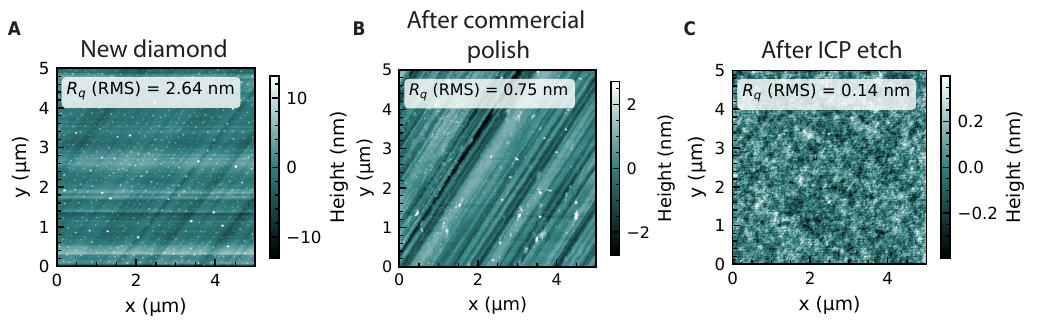}
\caption{\textbf{AFM images of diamond surface.} A) Diamond as delivered by supplier. B) Diamond after commercial polishing service. C) Diamond after ICP etch using Ar/Cl\textsubscript{2} and O\textsubscript{2}.}
\label{fig:diamond_afm}
\end{figure}

We use electronic grade diamond from Element Six with a $\langle100\rangle$ top surface. They arrive cut and polished with surface roughness of 2.64 nm, as shown in Fig.~\ref{fig:diamond_afm}A. The diagonal stripes are a remnant of the polishing process. Subsequent polishing by the commercial diamond polishing facility Almax easyLab results in a surface roughness of 0.75 nm as shown in Fig.~\ref{fig:diamond_afm}B. Finally, we perform  a cycled Ar/Cl\textsubscript{2} and O\textsubscript{2} inductively coupled plasma (ICP) etch \cite{ruf2019optically}, with which we obtain a surface roughness of 0.14 nm as shown in Fig.~\ref{fig:diamond_afm}C. The etch has an additional purpose of removing sub-surface polishing induced damage, which is important for the creation of high-quality, strain-sensitive SiV centers.

\subsection{HiPIMS AlN growth on diamond}
\label{sec:HiPIMS_on_diamond}
\begin{figure}[h!]
\centering
\includegraphics[width=0.65\textwidth]{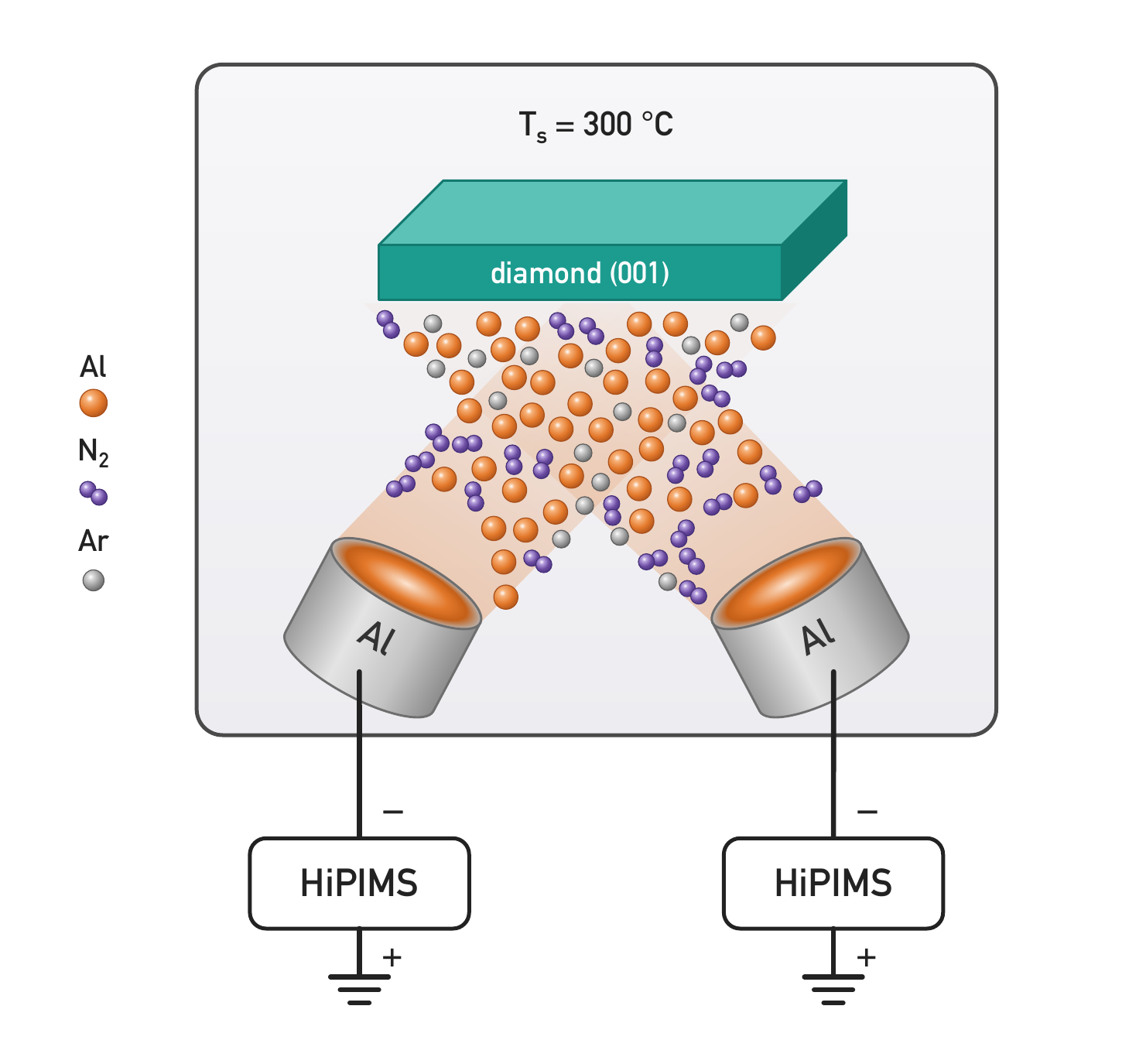}
\caption{\textbf{HiPIMS configuration.} Schematic of the sputter-up confocal geometry used for HiPIMS deposition of an AlN film on a diamond wafer.}
\label{fig:HiPIMS_EMPA}
\end{figure}

Wurtzite AlN and cubic diamond differ in both lattice parameter and crystal symmetry, so there is no straightforward epitaxial relationship between these two materials to promote single-domain epitaxial growth. Sputtered AlN consequently tends towards a broad mixed texture, giving wide rocking curves and a degraded piezoelectric response. The AlN thin film was deposited using synchronized HiPIMS in a custom-built AJA ATC-1800 chamber with a base pressure of $<1\times10^{-6}$ Pa. Two type-2 unbalanced magnetrons in the chamber were equipped with 2-inch Al targets (Kurt J. Lesker Company; purity: 99.999 at.\%). The film was grown using confocal sputter-up geometry, see Fig. \ref{fig:HiPIMS_EMPA}. The diamond substrate was positioned at a working distance of 12 cm and was heated from the back using 5 halogen lamps, ensuring uniform heat distribution across the whole sample holder. The substrate was baked out at 500 °C for 1 hour in the deposition chamber prior to the deposition. The deposition was performed at a substrate temperature of 300 °C. The substrate was rotated at approximately 15 rpm to promote uniform film growth. The deposition was performed at a pressure of 0.36 Pa, with the flow rates of Ar and N$_2$ in the chamber maintained at 20/12 (sccm/sccm). Power to the sputtering target was supplied by Io-nautics HiPSTER 1 power supplies. The film was deposited at a time-averaged power of 100 W, with a pulsing frequency of 10 kHz and 10 \textmu s pulse width. These settings resulted in a peak current density of 0.4 A/cm$^2$. The substrate holder was electrically floating throughout the deposition. Synchronized floating potential HiPIMS (SFP-HiPIMS) is used for Al+ ion acceleration towards the substrate. For SFP-HiPIMS, an offset of 12 \textmu s between the magnetron pulses is introduced (i.e. the second pulse starts 12 \textmu s after the first one) with the goal to accelerate the incident Al+ ions but not Ar+ ions by means of the substrate’s floating potential induced during the pre-existing discharge. More details can be found in Ref. \cite{Patidar:2025}. Because this scheme requires no applied substrate bias, it is well suited for insulating substrates such as diamond.

\begin{figure}[h!]
\centering
\includegraphics[width=1.0\textwidth]{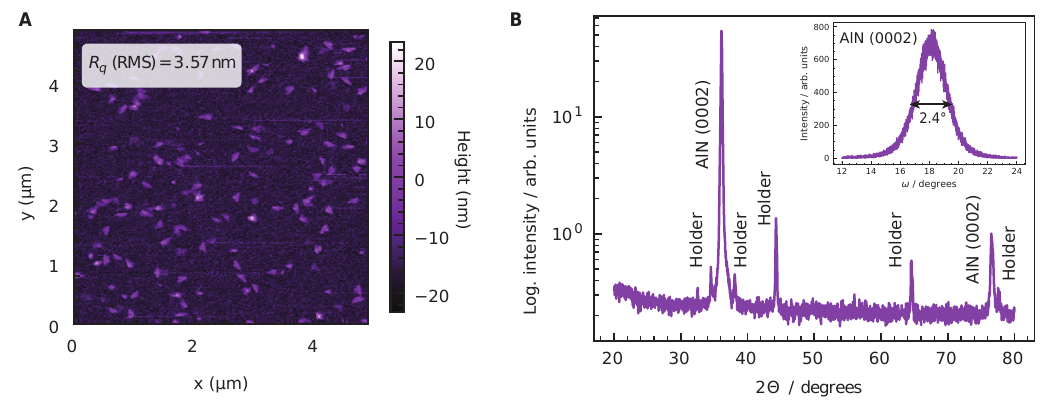}
\caption{\textbf{HiPIMS AlN thin film characterization.} A) AFM image of the AlN film showing RMS surface roughness of 3.57 nm. B) $\theta$--$2\theta$ scan with the [0002] AlN peak indicated. Inset shows rocking curve of the [0002] reflection peak. }
\label{fig:AlN_fab}
\end{figure}

This process yields a $\sim$1 \textmu m-thick AlN film with a RMS surface roughness of 3.57 nm, as shown in Fig. \ref{fig:AlN_fab}A. The film surface contains the triangular-shape structures known as abnormally oriented grains (AOG) \cite{patidar2024deposition}. As mentioned in the main paper, the final surface roughness of the HBAR AlN domes is $\approx 0.88$~nm with significantly fewer visible grains. We assume that the isotropic etch (see Sec. \ref{sec:dhbar_fab}) smoothens the AlN layer further. X-ray diffraction confirms a strong c-axis ([0001]) texture. The $\theta$--$2\theta$ scan is dominated by the AlN [0002] reflection, with no secondary orientations significantly above the background, as shown in Fig. \ref{fig:AlN_fab}B. The corresponding rocking curve ($\omega$-scan) of the [0002] reflection, seen as an inset of Fig. \ref{fig:AlN_fab}B, has a FWHM of 2.4$^\circ$. This value lies well within the range associated with strong piezoelectric coupling in AlN. The c-axis electromechanical coupling constant saturates at its near-epitaxial value once the [0002] rocking-curve FWHM falls below $\sim 4^\circ$~\cite{naik:2000aln}. The low surface roughness, the single-orientation and the low rocking curve of the AlN film makes it well suited as the piezoelectric transducer layer of our HBARs. 

\subsection{AlN-diamond interface}
The acoustic quality of the HBAR also depends on the AlN-diamond interface, across which the transducer launches phonons into the diamond. A disordered or chemically reacted interfacial layer would act as an acoustically lossy, piezoelectrically inactive region and introduce an impedance discontinuity, degrading both the transducer efficiency and the resonator Q. We therefore examine this interface by cross-sectional STEM.

\begin{figure}[h!]
\centering
\includegraphics[width=1.0\textwidth]{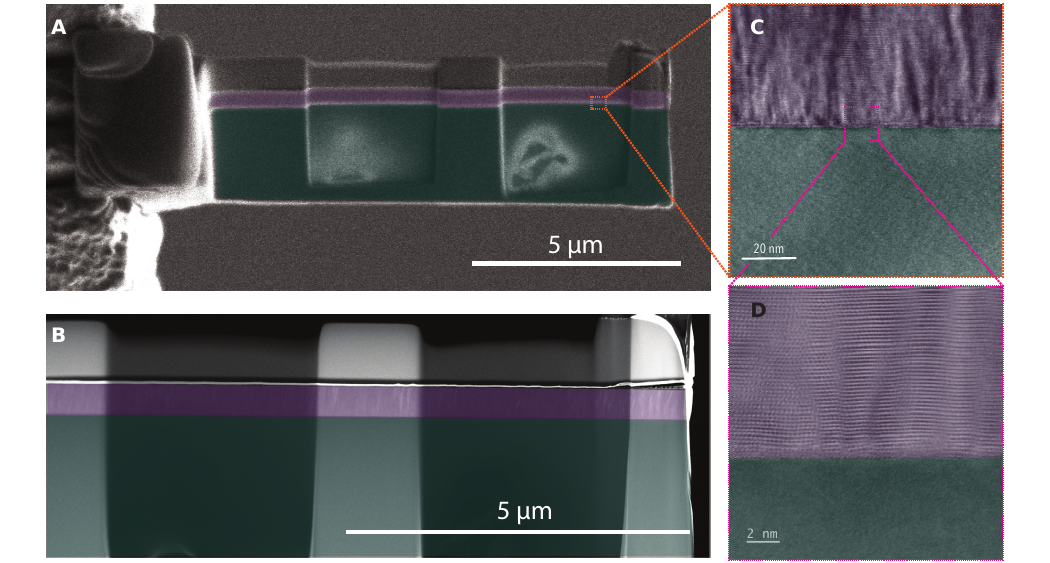}
\caption{\textbf{Transmission electron microscopy of the AlN-diamond interface.} A) SEM overview of the FIB lamella with two milled windows through the AlN (false-colored purple) on diamond (false-colored green). B) STEM dark field image of the FIB lamella C) Magnified bright field STEM view of the interface. D) Further magnification showing columnar AlN nucleating directly at the interface with no amorphous interlayer.}
\label{fig:TEM}
\end{figure}

We extracted a lamella by focused ion beam (FIB) milling from a sacrificial region of the coated diamond, away from any functional device. Fig. \ref{fig:TEM}A shows an SEM overview of the lamella containing two electron-transparent windows. The dark field image in Fig. \ref{fig:TEM}B resolves the interface. The AlN film is predominantly columnar, consistent with the strong c-axis texture measured by XRD (Fig. \ref{fig:AlN_fab}). Figure \ref{fig:TEM}C shows a bright field image of the AlN-diamond interface where the columns become more visible. Finally, Fig. \ref{fig:TEM}D shows that the columnar AlN nucleates directly at the diamond surface, its lattice fringes extending to the boundary with no intervening amorphous or reacted interlayer. Despite the large lattice and symmetry mismatch between wurtzite AlN and cubic diamond, the interface is abrupt and smooth. The absence of a disordered nucleation layer means that the AlN is piezoelectrically active across its full thickness and presents a clean acoustic boundary to the diamond, both favorable for efficient phonon actuation into the HBAR.

\section{Device fabrication}
\label{sec:dhbar_fab}
\begin{figure}[h!]
\centering
\includegraphics[width=1.0\textwidth]{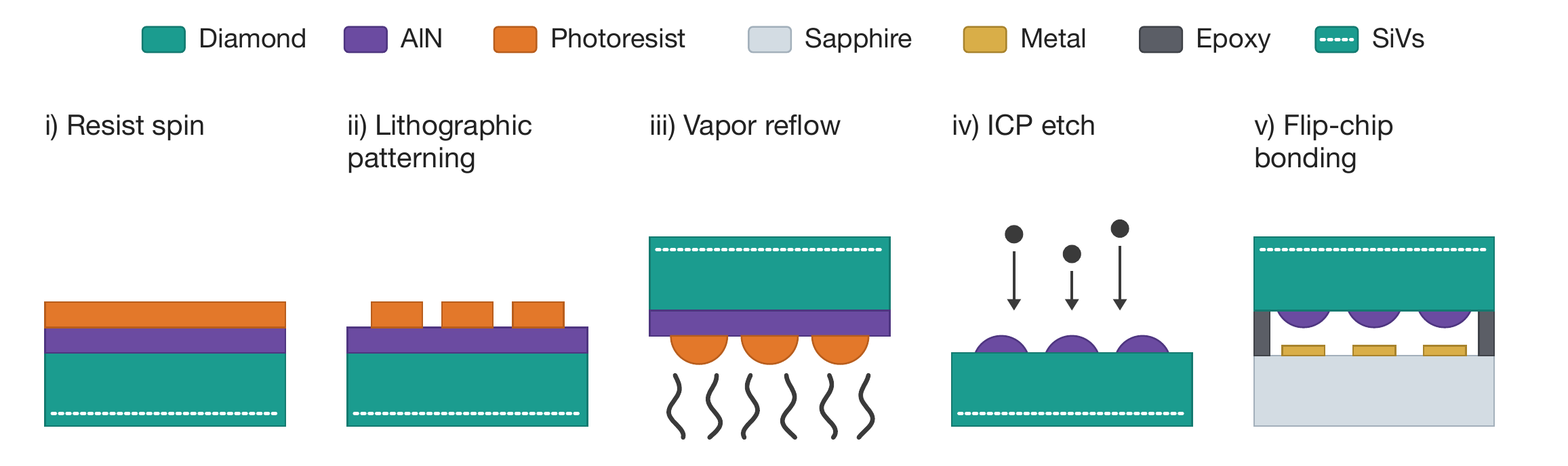}
\caption{\textbf{Device fabrication.} (i) Photoresist is spin-coated onto the AlN-on-diamond substrate. (ii) The resist is patterned into disks by photolithography. (iii) The sample is inverted and the resist is reflowed in solvent vapor into domes. (iv) The dome profile is transferred into the AlN by ICP etching. (v) The diamond is flip-chip bonded with epoxy onto a sapphire substrate with patterned CPWs using either Al or Au. White dotted line indicates SiV layer. Figure is not to scale.}
\label{fig:dhbar_fab}
\end{figure}

The complete fabrication of a diamond HBAR, from the as-received diamond plate to the finished device, consists of the following steps:
\begin{enumerate}
    \item Diamond surface preparation (Sec.~\ref{sec:diamond_surface_preperation}).
    \item Si ion implantation (Sec.~\ref{sec:SiV_creation}).
    \item HiPIMS growth of AlN on diamond (Sec.~\ref{sec:HiPIMS_on_diamond}).
    \item Diamond HBAR microfabrication (described below).
\end{enumerate}

After material processing, the 9-dome diamond HBAR sample is fabricated in the five steps summarized in Fig. \ref{fig:dhbar_fab}. The microfabrication of the diamond HBAR largely follows the procedure described in Ref.~\cite{Garcia:2026}, which is based on Ref.~\cite{chu2018creation}. Our adjustments to this procedure are described below. 

The diamond substrate measures only 4~mm~$\times$~4~mm, and on such a small plate the spin-coated resist forms pronounced edge beads at the corners, resulting in a non-uniform film. We therefore centered the dome pattern on the plate, where the resist is most uniform.
\begin{figure}[h!]
\centering
\includegraphics[width=1\textwidth]{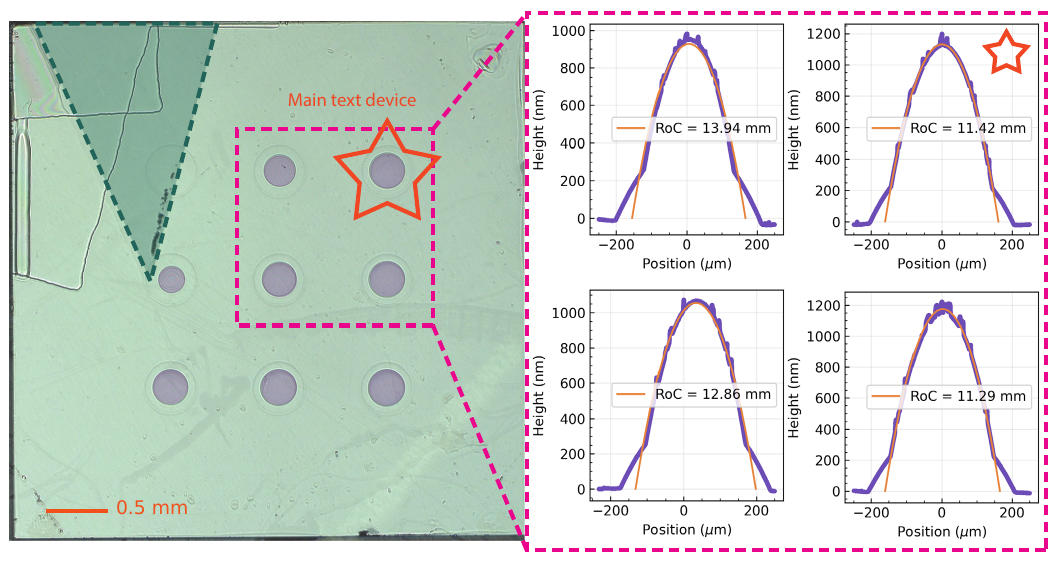}
\caption{\textbf{Diamond HBAR dome profilometry.} Left: microscope image of the 9-dome HBAR device, with AlN domes false-colored in purple. The green shaded area marks the clamp used to fasten and thermalize the diamond sample during AlN deposition. Right: profilometer scans of four representative domes with fitted RoC. Orange star indicates device used in the main text.}
\label{fig:dhbar_domes}
\end{figure}

Figure \ref{fig:dhbar_domes} shows the completed device. Of the nine domes patterned, eight were successfully fabricated and seven met the target geometry. The shortfall originates from a clamp used during the HiPIMS AlN deposition, which both fastened the sample and thermally anchored it to the holder (dark green region in Fig. \ref{fig:dhbar_domes}). This resulted in the absence of AlN in that region. Height-profile scans of four qualifying domes, including the dome used in the main text,  are shown to highlight the uniformity of our devices, alongside the microscope image of the full device in Fig. \ref{fig:dhbar_domes}. Fitting the AlN surface profile yields the radius of curvature (RoC) of each dome, which we convert into the rms width $\sigma$ of the Gaussian amplitude profile at 3\,GHz using the beam propagation simulations of  Sec. \ref{sec:beamprop}. The resulting widths all fall within 38--43~\textmu m. 

Finally, on a sapphire substrate, we pattern circular co-planar waveguide (CPW) antennas whose size is matched to the mode widths for piezoelectric actuation, together with epoxy spacers for flip-chip bonding.

\section{Low-temperature characterization of HBARs}
\begin{figure}[h!]
\centering
\includegraphics[width=0.8\textwidth]{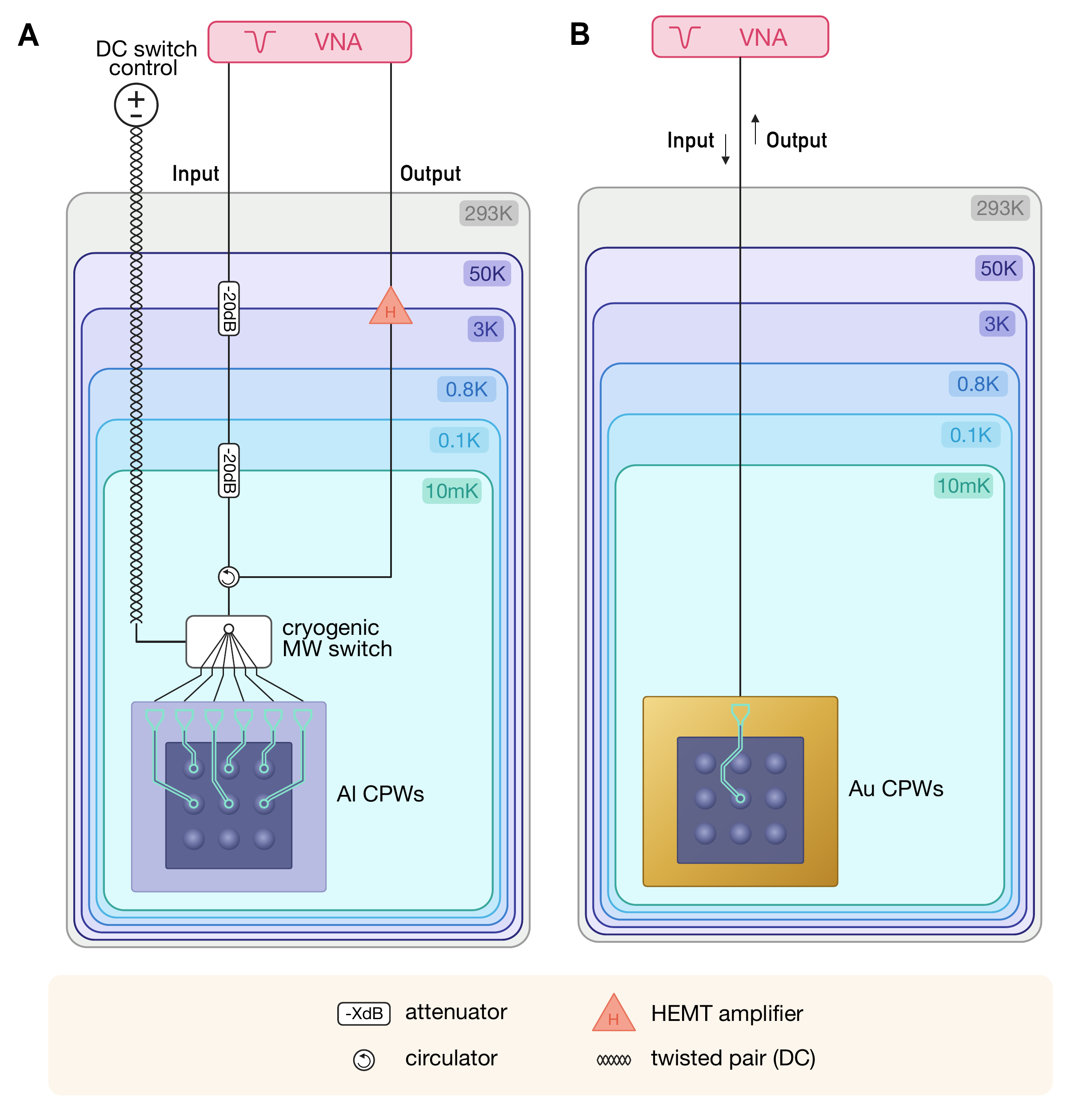}
\caption{\textbf{Low-temperature microwave reflectometry setup.} A) Setup for multiplexed characterization of HBARs. B) Setup for SiV measurements. See text for details.}
\label{fig:MW_cryo}
\end{figure}

We perform low-temperature microwave characterization of the HBARs using the setup shown in Fig. \ref{fig:MW_cryo}. A vector network analyzer (VNA, Keysight, P5004A) is used to measure the HBAR $S_\mathrm{11}$. The sample is mounted to the mixing chamber (MXC) flange of a dilution refrigerator (Bluefors, LD400) with a base temperature of $\sim 7$~mK. 40 dB of attenuation is used to thermalize the VNA supplied microwave probe tone. At the mixing chamber flange, the probe is connected to a circulator that transmits the signal to a cryogenic microwave switch (Radiall, R583423141) gated using the QphoX Cryogenic Microwave Switch Control Module. It allows for switching between up to six output ports that are connected to six of the on-chip CPW antennas and thus enables characterizing multiple devices without thermally cycling the dilution refrigerator. The reflected signal is separated from the probe signal by the circulator and amplified by a high-electron-mobility transistor (HEMT, Low Noise Factory, LNF-LNC4\_16C). Sweeping the probe and recording the $S_\mathrm{11}$ traces enables the extraction of acoustic mode properties over several gigahertz, as described in the main text.

We characterize the HBARs in two cryogenic setups, shown in Fig.~\ref{fig:MW_cryo}. We used setup A first, to characterize as many HBARs as possible in a single cooldown. In this setup, the CPWs are made of Al, which is superconducting at base temperature, and are designed for an impedance of 50~$\Omega$ to minimize loss. Because the input and output lines are separate, the HEMT can amplify the reflected signal, which allows measurements at low probe powers. The circulator and HEMT limit the measurement bandwidth to 4--12~GHz.

Setup B provides optical access and is used for the SiV measurements presented in the main text. Here, the sample is mounted on piezoelectric positioners and scanners (Attocube, see Sec.~\ref{sec:Optical_setup}), which thermalize it less well than the mount in setup A. To avoid operating close to the superconducting transition of Al, we replaced the Al CPWs with Au CPWs. Au is a normal metal with high electrical and thermal conductivity at low temperatures. We also made the CPWs as wide as possible over most of their length to reduce ohmic heating. A single line connects the VNA to the CPW and carries both the probe and the reflected signal. This line has no attenuators, circulator or amplifier. As a result, the probe power at the sample is higher than in setup A and the reflected signal is not amplified. However, the bandwidth is no longer limited by cryogenic microwave components, which gives access to HBAR modes down to 1~GHz.

Moving the sample from setup A to setup B took several mounting attempts. After the transfer, the modes with the highest quality factors in setup A had substantially lower quality factors. We attribute this to surface contamination from repeated handling. We continued measuring with the sample in this state, because the SiV--phonon interactions studied in this work do not require the highest-$Q$ modes.

\section{SiV creation}
\label{sec:SiV_creation}

\begin{figure}[h]
\centering
\includegraphics{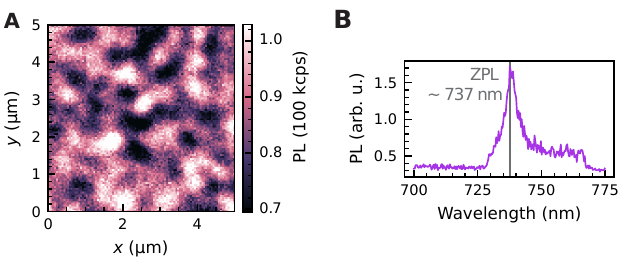}
\caption{\textbf{Room temperature SiV characterization.} A) Confocal image of the sample at room temperature. Note that the colorbar begins at 70,000 counts per second, thereby indicating the photoluminesence is distributed relatively uniformly across the sample.  B) Photoluminesence spectrum measured at room temperature with the SiV zero-phonon line indicated (grey line). Here, a 730 - 770 nm bandpass is used to isolate the signal.}
\label{fig:siv_char}
\end{figure}

To create SiVs, we implant 5 MeV $^{28}\mathrm{Si}4+$ ions from the 1.7 MV Tandetron accelerator at the Laboratory of Ion Beam Physics (LIP), ETH Zurich. The diamond sample was mounted in the ion microbeam end-station at normal incidence to the ion beam. We use a fluence of $\sim 1.3 \times 10^{10}$~cm\textsuperscript{-2}. Based on a Transport of Ions in Matter (TRIM) calculation using the Stopping Range of Ions in Matter (SRIM) simulation package, we estimate a peak Si ion range of $1.54$~\textmu m. Subsequently, the diamond is annealed in a high-vacuum oven to activate the Si and repair implantation-induced lattice damage. The annealing procedure is as follows:

\begin{enumerate}
    \item ramp to $400$~\textsuperscript{$\circ$}C in 240 min and hold for 480 min,
    \item ramp to $800$~\textsuperscript{$\circ$}C in 720 min and hold for 480 min,
    \item ramp to $1100$~\textsuperscript{$\circ$}C in 720 min and hold for 480 min, and
    \item cool to room temperature at vacuum.
\end{enumerate}

The slow temperature ramps are used to maintain a high vacuum environment (pressure below $\sim 10^{-7}$~mbar) throughout the anneal and prevent diamond oxidation. At $800$~\textsuperscript{$\circ$}C, vacancies diffuse and can form SiVs, while at $1100$~\textsuperscript{$\circ$}C the formation of spurious defects that might otherwise degrade the properties of the newly created SiVs is suppressed~\cite{chu2014coherent, yamamamoto2013extending}. Finally, surface graphite that is produced during the anneal is removed by immersion in hot tri-acid solution (1:1:1 (70\% HNO\textsubscript{3}):(96\% H\textsubscript{2}SO\textsubscript{4}):(70\% HClO\textsubscript{4}) at $178$~\textsuperscript{$\circ$}C) for 2~h. These fabrication steps occur following the etch described in the Section~\ref{sec:diamond_surface_preperation} and prior to AlN deposition. 

We confirm the presence of SiVs by imaging the surface in a room temperature confocal microscope and by measuring the photoluminesence spectrum (see Fig.~\ref{fig:siv_char}) under off-resonant excitation. The peak at $\sim 737$~nm -- the location of the SiV zero-phonon line (ZPL) -- confirms that SiVs were indeed created. We note that this peak is present across the whole diamond surface which indicates that the SiVs are at concentration where individual centers cannot be spatially resolved by off-resonant excitation.

\section{Optical setup for SiV characterization}
\label{sec:Optical_setup}
\begin{figure}[h!]
\centering
\includegraphics[width=1.0\textwidth]{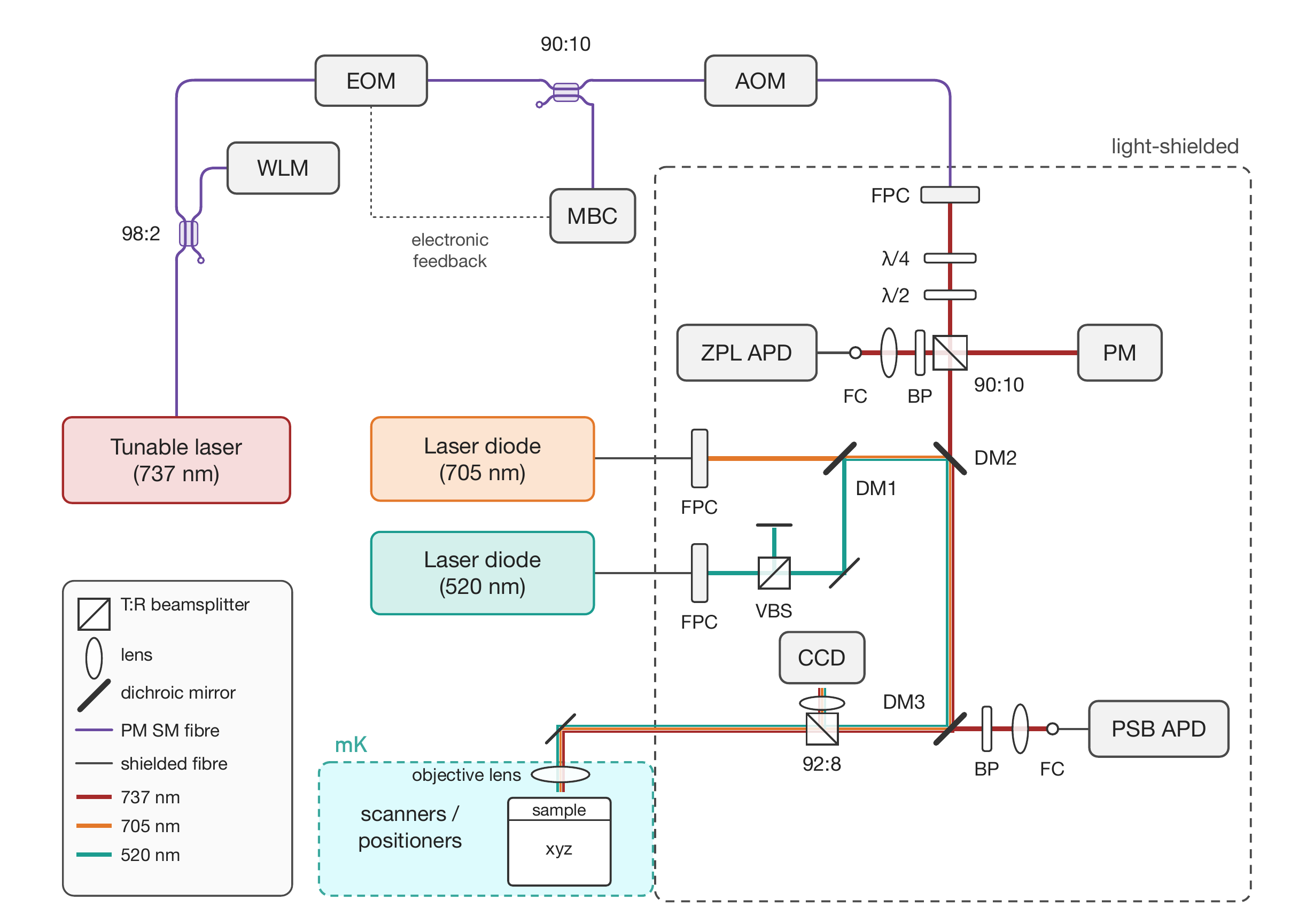}
\caption{\textbf{Optical setup for SiV characterization.} WLM: wavelength meter; EOM: electro-optic modulator; AOM: acousto-optic modulator; MBC: modulator bias controller; FPC: fiber port collimator; $\lambda/4$, $\lambda/2$: quarter- and half-wave plates; BP: bandpass filter; FC: fiber coupler; ZPL APD, PSB APD: avalanche photodiodes for zero-phonon-line and phonon-sideband detection; PM: power meter; DM: dichroic mirror; VBS: variable beamsplitter; CCD: charge-coupled device camera.}
\label{fig:opt_setup}
\end{figure}

We characterize the SiVs at millikelvin temperatures using the setup shown schematically in Fig. \ref{fig:opt_setup}. We use an external-cavity diode laser (Toptica, DL Pro, $\sim 737$~nm) for resonant excitation. The laser wavelength is measured by a wavelength meter (WLM, HighFinesse, WS7-30). Electro-optic- (EOM, Jenoptik) and acousto-optic modulators (AOM, Brimrose) are used to control the laser power and create pulses. It is coupled into a free-space confocal scanning microscope. We control the polarization of the $\sim 737$~nm laser with a $\lambda/4$- and $\lambda/2$-plate and measure its power with an optical power meter (PM). In addition, we perform off-resonant excitation of the emitters by combining the beams of a green and a red laser diode (Cobolt-06 MLD 520 and 705\,nm) with dichroic mirror 1 (DM1, long pass 532\,nm), following the method used in \cite{Evans:2016}. The green laser is additionally used for charge repumping during resonant excitation, and its power can be set continuously using a variable beam splitter (VBS) in its path.

The combined beam is directed through an anti-reflection-coated window on top of the dilution refrigerator and sent down to a low-temperature, high-NA objective lens (Attocube, LT-APO/NIR/0.81) at the base plate. The sample sits on a stack of nano-positioners (Attocube, ANPz101/RES/LT/HV, $2\times$~ANPx101/RES/LT/HV) that enable coarse positioning of the sample relative to the focus of the objective in all three spatial dimensions and over a range of $5\,\mathrm{mm}$. Fine lateral scanning is achieved with piezo-based scanners with sub-nm resolution (Attocube, ANSxy100lr/LT/HV). The optical setup inside the dilution refrigerator closely resembles the setups implemented in previous works \cite{Kurokawa2025, Adambukulam2024}.

A portion of the signal reflected from the sample is focused onto a CCD camera for information on the sample position. For resonant confocal imaging and photoluminescence excitation (PLE) measurements, photons emitted in the phonon sideband (PSB) of the SiV spectrum are collected after resonant excitation. The signal is separated from the excitation by dichroic mirror 3 (DM3, long pass 740\,nm). The remaining reflection signal is further removed by a bandpass filter (BP, 749-790\,nm), and the PSB signal is focused onto a shielded multimode fiber's core that acts as a pinhole (fiber coupler, FC). The fiber is connected to an avalanche photodiode (APD, Excelitas, SPCM-780-44-FC) for single-photon counting. For confocal imaging with off-resonant excitation, the zero-phonon line (ZPL) of the SiV spectrum is separated from the PSB and the excitation signal by dichroic mirror 3 and a tunable bandpass at 45$^\circ$ incidence angle that serves as a dichroic mirror (DM2, long pass 729\,nm), respectively, passes a bandpass filter (BP, 720-820\,nm) for further removal of reflection signal, and is focused onto a shielded single-mode fiber that is connected to a second APD. 

We use a separate room-temperature confocal scanning microscope to confirm SiV creation in diamond samples and characterize their spatial density prior to low-temperature characterization. We perform off-resonant excitation using the green and red lasers and detect photons from the full SiV spectrum with a single APD. For confocal imaging, lateral scanning is achieved with a 2-axis scanning galvo mirror system (Thorlabs, GVS012/M) and a 4f-lens system. A spectrometer (Andor, Kymera-328i) is used to confirm detected emitters as SiVs.

\section{Input power to phonon-number calibration}
\label{sec:power_calibration}

To interpret the sideband spectra, we require the mean intracavity phonon number $\bar n$ established by a resonant microwave drive, referred to the power at the microwave signal generator output. The calibration proceeds in three steps: (1) The known output power is propagated to the CPW antenna through the independently measured one-way attenuation of the drive line. (2) The resulting incident power is converted to a stored acoustic energy using the mode's external and internal coupling rates. (3) That energy is divided by the single-phonon energy $\hbar\omega_m$ to give $\bar n$.\\

\begin{figure}[h!]
\centering
\includegraphics[width=0.6\textwidth]{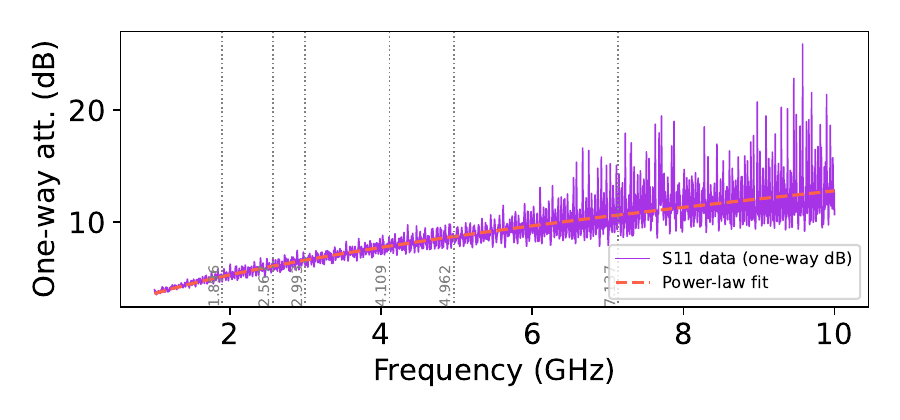}
\caption{\textbf{Drive-line attenuation calibration.} One-way attenuation $\alpha = -\tfrac{1}{2}|S_{11}|_{\mathrm{dB}}$ of the microwave drive line (purple), obtained from the off-resonance background of a broadband reflection measurement via Eq.~\eqref{eq:alpha_def}. The red dashed line is a free-exponent power-law fit, Eq.~\eqref{eq:powerlaw}. Vertical dotted lines mark the frequencies (labeled in GHz) of the acoustic modes used in this work. The fit evaluated at these frequencies sets the attenuation used to convert instrument power to device power via Eq.~\eqref{eq:pdev}. The fast ripple about the fit, caused by impedance mismatches in the microwave lines, is propagated as a systematic uncertainty on $P_{\mathrm{dev}}$ and $\bar n$.}
\label{fig:power_cal}
\end{figure}

The microwave source delivers a known RMS output power $P_{\mathrm{in}}$. Only a fraction of $P_{\mathrm{in}}$ reaches the device, because the drive line has a frequency-dependent insertion loss, which we characterize in reflection. We quantify this loss by the one-way attenuation $\alpha(\omega)$, expressed in dB and defined as a positive number. A one-way attenuation $\alpha$ reduces the power at the antenna by a factor $10^{-\alpha/10}$ and the voltage amplitude by a factor $10^{-\alpha/20}$. A broadband reflection scan measures the round-trip loss of the line, $|S_{11}|_{\mathrm{dB}} = 20\log_{10}|S_{11}| = 10\log_{10}|S_{11}|^{2}$. Off resonance, the antenna reflects nearly all incident power, so the background of $|S_{11}|_{\mathrm{dB}}$ corresponds to twice the one-way loss, and
\begin{equation}
    \alpha(\omega) = -\tfrac{1}{2}\,|S_{11}(\omega)|_{\mathrm{dB}} = -10\log_{10}|S_{11}(\omega)| .
    \label{eq:alpha_def}
\end{equation}
A wide sweep (1--10~GHz, Fig.~\ref{fig:power_cal}) samples $\alpha$ across all driven modes in a single acquisition. We fit the result to a power law
\begin{equation}
    \alpha(\omega) = a\left(\frac{\omega}{\omega_0}\right)^{p} + c, \qquad \omega_0 = 2\pi\times 1~\mathrm{GHz},
    \label{eq:powerlaw}
\end{equation}
with amplitude $a$ (in dB), exponent $p$, and a small constant offset $c$ (in dB) as fit parameters. We leave the exponent $p$ free because the two dominant loss mechanisms scale differently with frequency. Skin-effect loss scales as $\omega^{1/2}$ and dielectric loss as $\omega$. Fitting $p$ therefore lets the data set the effective scaling ($\tfrac12 < p < 1$). The fit yields $a = 3.63$~dB, $p = 0.546$ and $c = -0.06$~dB. The exponent close to $\tfrac12$ indicates that skin-effect loss dominates. With $P_{\mathrm{in}}$ in linear units (W), the power at the antenna is
\begin{equation}
    P_{\mathrm{dev}}(\omega_m) = P_{\mathrm{in}}\,10^{-\alpha(\omega_m)/10}.
    \label{eq:pdev}
\end{equation}

On resonance, the incident power $P_{\mathrm{dev}}$ builds up a stored acoustic energy in the driven mode. For a resonator mode measured in reflection, input-output theory gives the intracavity energy
\begin{equation}
    U(\omega_m) = \frac{4\kappa_{\mathrm{ext}}}{\kappa_{\mathrm{tot}}^{2}}\,
    P_{\mathrm{dev}}(\omega_m),
    \label{eq:Ucav}
\end{equation}
where $\kappa_{\mathrm{ext}} = \omega_m/Q_{\mathrm{ext}}$ is the external coupling rate and $\kappa_{\mathrm{tot}} = \kappa_{\mathrm{ext}} + \kappa_{\mathrm{int}} = \omega_m/Q_{\mathrm{tot}}$ the total energy decay rate, with $Q_{\mathrm{tot}}^{-1} = Q_{\mathrm{int}}^{-1} + Q_{\mathrm{ext}}^{-1}$. The internal and external quality factors are taken from the reflectometry fit. For the mean intracavity phonon number we then get 
\begin{equation}
    \bar n(\omega_m) = \frac{U(\omega_m)}{\hbar\omega_m}
    = \frac{4\kappa_{\mathrm{ext}}}{\kappa_{\mathrm{tot}}^{2}}
      \frac{P_{\mathrm{dev}}(\omega_m)}{\hbar\omega_m}
    = \frac{4\,Q_{\mathrm{tot}}^{2}}{Q_{\mathrm{ext}}}
      \frac{P_{\mathrm{dev}}(\omega_m)}{\hbar\omega_m^{2}}.
    \label{eq:nbar}
\end{equation}

Equation~\eqref{eq:nbar} provides the link between the fitted sideband coefficient $\beta$ and the zero-point strain, Eq.~(6) of the main text. Since $\beta$ is defined with respect to the source power, $x=\beta\sqrt{P_{\mathrm{in}}}$, whereas the strain at the device scales with $\sqrt{P_{\mathrm{dev}}}=\sqrt{P_{\mathrm{in}}}\,10^{-\alpha/20}$, the attenuation enters that conversion as the amplitude factor $10^{\alpha/20}$.

The measured one-way attenuation in Fig.~\ref{fig:power_cal} shows pronounced ripples whose amplitude grows with frequency. They originate from impedance mismatches in the microwave lines and are not captured by the smooth power law of Eq.~\eqref{eq:powerlaw}. They therefore represent a systematic uncertainty in our power calibration. We quantify it at each mode frequency as the standard deviation $\sigma_\alpha(\omega_m)$ of the fit residuals within a 300~MHz window centered on $\omega_m/2\pi$, and propagate it to all derived quantities. 

\section{Static $E_g$-strain effect on sideband formation}
\label{sec:static_strain}

The strain energies for a manifold $m\in\{g,u\}$ in the SiV Hamiltonian (see Eq.~(1) in the main text) are~\cite{meesala2018strain} 
\begin{align}
    \epsilon_{A_{1g}}^{m} &= t_{\perp,m}(\varepsilon_{xx}+\varepsilon_{yy}) + t_{\parallel,m}\varepsilon_{zz}, \nonumber\\
    \epsilon_{E_{gx}}^{m} &= d_{m}(\varepsilon_{xx}-\varepsilon_{yy}) + f_{m}\varepsilon_{zx}, \label{eq:strainenergies}\\
    \epsilon_{E_{gy}}^{m} &= -2 d_{m}\varepsilon_{xy} + f_{m}\varepsilon_{yz}, \nonumber
\end{align}
where $\varepsilon_{ij}$ are the strain components in the SiV coordinate frame, with $z$ along the SiV symmetry axis, and $t_{\perp,m}$, $t_{\parallel,m}$, $d_m$ and $f_m$ are the SiV strain susceptibilities (Table~\ref{tab:sideband_params}). 

The HBAR mode is a longitudinal standing wave along the $[001]$ axis of the diamond (Sec.~II of the main text). At the emitter, it produces a uniaxial strain $\varepsilon_\parallel\,s(t)$ along $[001]$, where $s(t)\equiv\sin(\omega_{\mathrm m}t)$ and $\varepsilon_\parallel=2S_\parallel^{\mathrm{zpf}}\sqrt{\bar n}$ is the peak amplitude for a mean phonon number $\bar n$ and zero-point strain $S_\parallel^{\mathrm{zpf}}$. All four $\langle111\rangle$ SiV orientations make the same angle of $54.7^\circ$ with $[001]$ and are equivalent by symmetry, so it suffices to treat one. We choose its $x$ axis such that $[001]$ lies in the SiV $xz$ plane. The unit vector along $[001]$ is then $\hat u=(-\sqrt{2/3},\,0,\,1/\sqrt3)$ in the SiV frame, and the strain tensor $\varepsilon_{ij}=\varepsilon_\parallel\,u_iu_j\,s(t)$ becomes
\begin{equation}
    \varepsilon
    = \varepsilon_\parallel\,s(t)
    \begin{pmatrix}
    \tfrac23 & 0 & -\tfrac{\sqrt2}{3}\\[4pt]
    0 & 0 & 0\\[4pt]
    -\tfrac{\sqrt2}{3} & 0 & \tfrac13
    \end{pmatrix}.
    \label{eq:strain_proj}
\end{equation}
The axial component $\varepsilon_{zz}=\tfrac13\varepsilon_\parallel\,s(t)$ dominates the $A_{1g}$ part of the drive, since $|t_{\parallel,u}-t_{\parallel,g}|\gg|t_{\perp,u}-t_{\perp,g}|$ (Table~\ref{tab:sideband_params}). Inserting Eq.~(\ref{eq:strain_proj}) into Eq.~(\ref{eq:strainenergies}), the $E_g$ part of the drive has a single component,
\begin{equation}
    \epsilon_{E_{gx},\mathrm{AC}}^{m} = \tfrac13\bigl(2d_m-\sqrt2\,f_m\bigr)\,\varepsilon_\parallel,
    \qquad
    \epsilon_{E_{gy},\mathrm{AC}}^{m} = 0.
    \label{eq:drive_proj}
\end{equation}

The C transition connects the lower orbital branches of the ground and excited manifolds. $A_{1g}$ strain shifts its frequency by $g_{A_{1g}}\varepsilon_{zz}$ (Eq.~(3) of the main text), with $g_{A_{1g}}\equiv t_{\parallel,u}-t_{\parallel,g}$ and $g_{A_{1g}}/2\pi=-1.7$\,PHz/strain from Ref.~\cite{meesala2018strain} or $-0.61$\,PHz/strain from Ref.~\cite{huang2026dissipation}. The drive therefore modulates the transition frequency with amplitude $g_{A_{1g}}\varepsilon_\parallel/3$, which produces sidebands at multiples of $\omega_{\mathrm m}$ with modulation intensity
\begin{equation}
    x(\bar n)
    = \frac{g_{A_{1g}}\,\varepsilon_\parallel}{3\,\omega_{\mathrm m}}
    = \frac{2g_{A_{1g}}\,S_{A_{1g}}^{\mathrm{zpf}}}{\omega_{\mathrm m}}\sqrt{\bar n},
    \label{eq:mod_intensity}
\end{equation}
where $S_{A_{1g}}^{\mathrm{zpf}}=S_\parallel^{\mathrm{zpf}}/3$ is the zero-point axial strain.

The $E_g$ part of the drive changes the C-transition frequency through the orbital splitting \cite{Maity:2020,chen2018orbital}. We write $\Delta_m$ for the orbital splitting of manifold $m$, shown in Fig.~3B of the main text. By Eq.~(2) of the main text, the lower branch of manifold $m$ is $E_-^m/\hbar=\epsilon_{A_{1g}}^m-\Delta_m/2$, with
\begin{equation}
    \Delta_m = \sqrt{(\lambda_{\mathrm{SO}}^m)^2 + 4(\epsilon_{E_{gx}}^m)^2 + 4(\epsilon_{E_{gy}}^m)^2},
    \label{eq:D_def}
\end{equation}
where the spin--orbit splitting $\lambda_{\mathrm{SO}}^m$ is the value of $\Delta_m$ without strain. We split each $E_g$ strain energy into a static part (DC), caused by defects in the lattice, and the drive (AC) of Eq.~(\ref{eq:drive_proj}),
\begin{equation}
    \epsilon_{E_{gx}}^m(t) = \epsilon_{E_{gx},\mathrm{DC}}^m + \epsilon_{E_{gx},\mathrm{AC}}^m\,s(t),
    \qquad
    \epsilon_{E_{gy}}^m = \epsilon_{E_{gy},\mathrm{DC}}^m .
    \label{eq:dc_drive_split}
\end{equation}
With $\Delta_m^{(0)}$ the value of $\Delta_m$ without the drive, the C-transition frequency $\omega_C=(E_-^u-E_-^g)/\hbar$ is
\begin{equation}
    \omega_C(t) = \omega_C^{0} + \frac{g_{A_{1g}}\varepsilon_\parallel}{3}\,s(t)
    + \tfrac12\bigl[\Delta_g(t)-\Delta_g^{(0)}\bigr] - \tfrac12\bigl[\Delta_u(t)-\Delta_u^{(0)}\bigr],
    \label{eq:omegaC_exact}
\end{equation}
where $\omega_C^{0}$ is the transition frequency without drive, which includes the static strain.

To expand $\Delta_m$ in powers of the drive amplitude $\epsilon_{E_{gx},\mathrm{AC}}^m$, we first write it as an explicit function of $s(t)$,
\begin{align}
    \Delta_m(t) &= \sqrt{\bigl(\Delta_m^{(0)}\bigr)^2 + 8\,\epsilon_{E_{gx},\mathrm{DC}}^m\,\epsilon_{E_{gx},\mathrm{AC}}^m\,s(t) + 4(\epsilon_{E_{gx},\mathrm{AC}}^m)^2\,s^2(t)}, \nonumber\\
    \Delta_m^{(0)} &= \sqrt{(\lambda_{\mathrm{SO}}^m)^2 + 4(\epsilon_{E_{gx},\mathrm{DC}}^m)^2 + 4(\epsilon_{E_{gy},\mathrm{DC}}^m)^2},
\end{align}
and expand it to second order in $\epsilon_{E_{gx},\mathrm{AC}}^m/\Delta_m^{(0)}$,
\begin{align}
    \Delta_m(t) &\approx \Delta_m^{(0)} + \Delta_m^{(1)}\,s(t) + \Delta_m^{(2)}\,s^2(t), \label{eq:D_taylor}\\
    \Delta_m^{(1)} &= \frac{4\,\epsilon_{E_{gx},\mathrm{DC}}^m\,\epsilon_{E_{gx},\mathrm{AC}}^m}{\Delta_m^{(0)}}, \nonumber\\
    \Delta_m^{(2)} &= \frac{2(\epsilon_{E_{gx},\mathrm{AC}}^m)^2}{\Delta_m^{(0)}}\left[1-\left(\frac{2\epsilon_{E_{gx},\mathrm{DC}}^m}{\Delta_m^{(0)}}\right)^{2}\right]. \nonumber
\end{align}
Inserting Eq.~(\ref{eq:D_taylor}) into Eq.~(\ref{eq:omegaC_exact}) and using $s^2(t)=[1-\cos(2\omega_{\mathrm m}t)]/2$ gives
\begin{equation}
    \omega_C(t) \approx \omega_C^{0} + \Delta\omega_{\mathrm{DC}} + \Delta\omega_1\,s(t) - \Delta\omega_{\mathrm{DC}}\cos(2\omega_{\mathrm m}t),
    \label{eq:omegaC}
\end{equation}
with
\begin{equation}
    \Delta\omega_1 = \frac{g_{A_{1g}}\varepsilon_\parallel}{3} - \tfrac12\bigl(\Delta_u^{(1)}-\Delta_g^{(1)}\bigr),
    \qquad
    \Delta\omega_{\mathrm{DC}} = \tfrac14\bigl(\Delta_g^{(2)}-\Delta_u^{(2)}\bigr).
    \label{eq:D1}
\end{equation}

Each term in Eq.~(\ref{eq:omegaC}) has a distinct effect on the spectrum. The term proportional to $s(t)$, oscillating at $\omega_{\mathrm m}$, modulates the transition frequency and produces a comb of lines at $\omega_C^0+\Delta\omega_{\mathrm{DC}}+k\,\omega_{\mathrm m}$, with integer $k$ and weights $J_k^2(x)$, where $x=\Delta\omega_1/\omega_{\mathrm m}$ is the modulation intensity. We call the $k=0$ line the carrier, in analogy with frequency modulation of an electromagnetic carrier, and the lines with $k\neq0$ the sidebands. Without static $E_g$ strain, $\Delta_m^{(1)}=0$ and $\Delta\omega_1=g_{A_{1g}}\varepsilon_\parallel/3$, the $A_{1g}$ result of Eq.~(\ref{eq:mod_intensity}). With static $E_g$ strain, the drive adds to an existing $E_g$ strain, so it changes $\Delta_m$ already to first order. This changes $x$ at a given $\bar n$ and biases the extracted zero-point strain (see below).

\begin{figure}[t!]
\centering
\includegraphics[width=\textwidth]{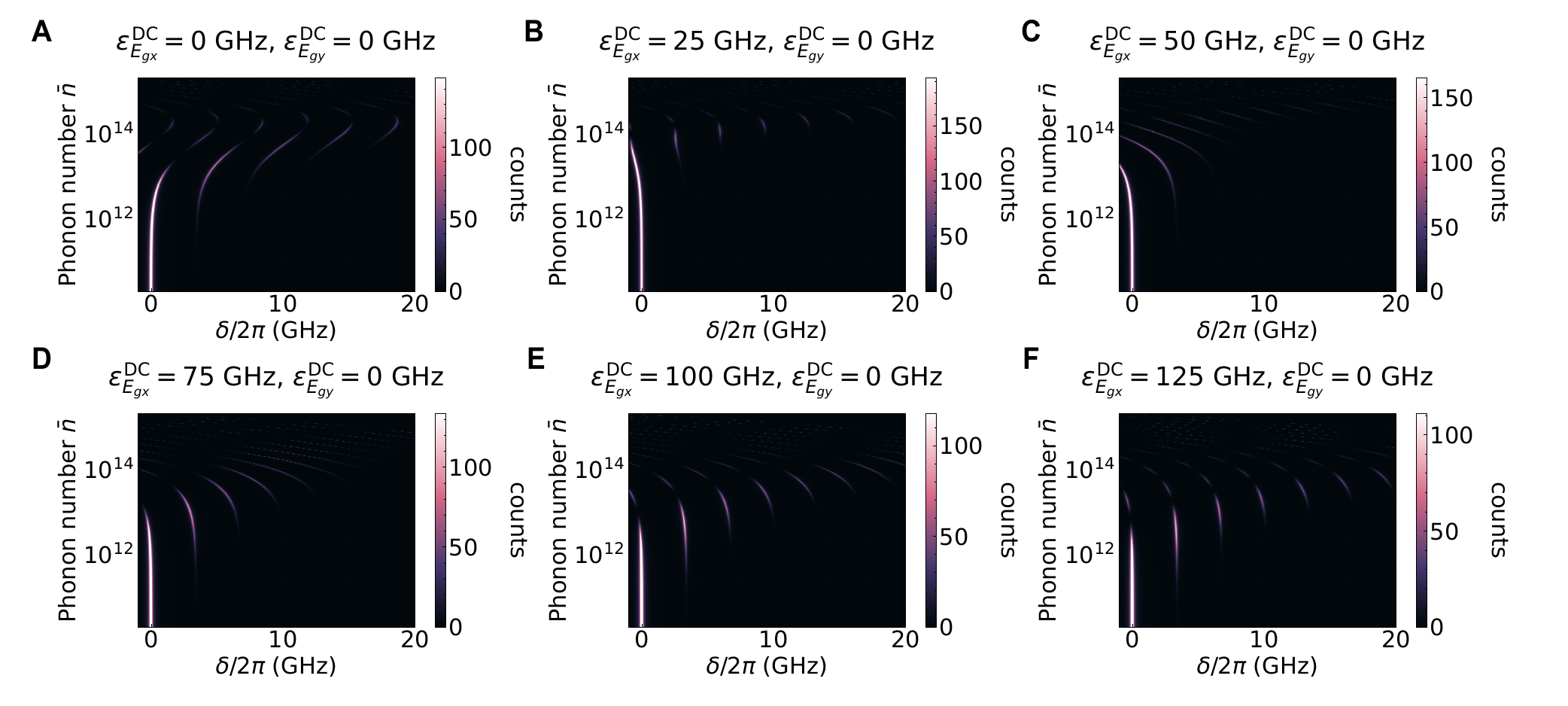}
\caption{\textbf{Simulated sideband spectra for different static $E_g$ strain.}
Simulated PLE spectrum of the SiV C transition (Eq.~(\ref{eq:sideband_map})) versus optical detuning $\delta$ from the undriven transition and intracavity phonon number $\bar n$ of the acoustic mode at $\omega_{\mathrm m}/2\pi=3.3942$\,GHz ($Q_{\mathrm{int}}=1.14\times10^{6}$, $Q_{\mathrm{ext}}=4.2\times10^{7}$). The strain at the emitter is the zero-point strain predicted from the HBAR geometry (Eq.~(7) of the main text), scaled by $2\sqrt{\bar n}$. Each panel (A--F) assumes a different static ground-state strain $\epsilon_{E_{gx},\mathrm{DC}}^{g}/2\pi$, with $\epsilon_{E_{gy},\mathrm{DC}}^{g}=0$. Each line has a Lorentzian profile of full width $\Gamma/2\pi=139$\,MHz.}
\label{ringdown_sideband}
\end{figure}

The constant term $\Delta\omega_{\mathrm{DC}}$ shifts the whole comb, carrier and sidebands alike. Since $\Delta_m^{(2)}>0$, the drive increases the period average of $\Delta_m$ in both manifolds, and the comb shifts by half the difference between the two increases. For an unstrained emitter, $\Delta_m^{(0)}=\lambda_{\mathrm{SO}}^m$ and $\Delta_m^{(2)}=2(\epsilon_{E_{gx},\mathrm{AC}}^m)^2/\lambda_{\mathrm{SO}}^m$, so
\begin{equation}
    \Delta\omega_{\mathrm{DC}}
    = \frac{1}{2}\left(
    \frac{(\epsilon_{E_{gx},\mathrm{AC}}^{g})^2}{\lambda_{\mathrm{SO}}^{g}}
    - \frac{(\epsilon_{E_{gx},\mathrm{AC}}^{u})^2}{\lambda_{\mathrm{SO}}^{u}}
    \right)\propto\bar n .
    \label{eq:dc_shift_unstrained}
\end{equation}
Static $E_g$ strain reduces $\Delta_m^{(2)}$ through the factor $1-(2\epsilon_{E_{gx},\mathrm{DC}}^m/\Delta_m^{(0)})^2$. As $\bar n$ increases, the sidebands grow in weight while the whole comb moves by $\Delta\omega_{\mathrm{DC}}$, which bends the lines in Fig.~\ref{ringdown_sideband}. The term at $2\omega_{\mathrm m}$ only redistributes weight among the existing lines.

\begin{figure}[t!]
\centering
\includegraphics[width=0.5\textwidth]{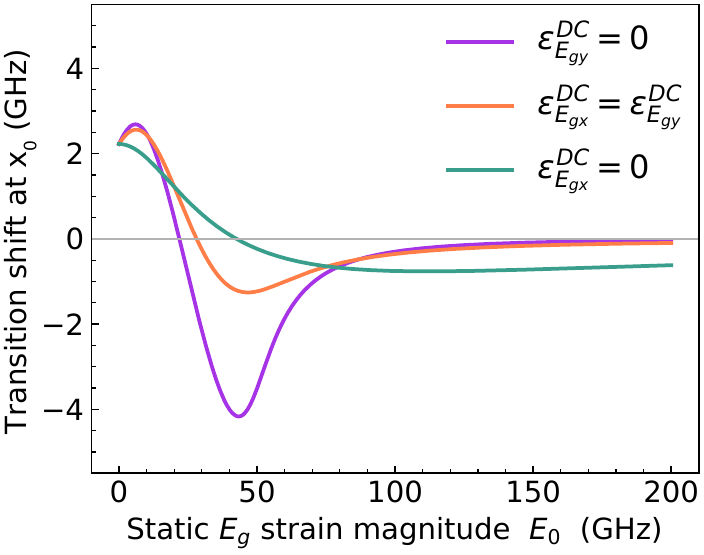}
\caption{\textbf{Transition shift versus static $E_g$ strain.} $\Delta\omega_{\mathrm{DC}}/2\pi$ at $x_0$ versus static $E_g$ strain magnitude $E_0$, for the mode at $\omega_{\mathrm m}/2\pi=3.3942$\,GHz.}
\label{fig:carrier_drift}
\end{figure}

The expansion of Eq.~(\ref{eq:D_taylor}) holds only for $|\epsilon_{E_{gx},\mathrm{AC}}^m|\ll\Delta_m^{(0)}/2$. Higher orders in the drive contribute to the same Fourier components of $\omega_C(t)$. Odd powers of $s(t)$ contain a component at $\omega_{\mathrm m}$ (for example, $s^3=(3s-\sin3\omega_{\mathrm m}t)/4$) and correct $\Delta\omega_1$, while even powers contain a constant (for example, $s^4=(3-4\cos2\omega_{\mathrm m}t+\cos4\omega_{\mathrm m}t)/8$) and correct $\Delta\omega_{\mathrm{DC}}$. At the strongest drives in Figs.~\ref{ringdown_sideband} and \ref{fig:carrier_drift}, $\epsilon_{E_{gx},\mathrm{AC}}^g$ reaches or exceeds $\lambda_{\mathrm{SO}}^g/2$, and these corrections are significant. For example, for an unstrained emitter coupled to the 3.39\,GHz mode, at $x_0=2.405$, which is the first zero of the Bessel function $J_0$, Eq.~(\ref{eq:dc_shift_unstrained}) gives $\Delta\omega_{\mathrm{DC}}/2\pi=3.1$\,GHz, whereas the exact value is 2.2\,GHz. For the simulations, we therefore compute both quantities from the exact $\omega_C(t)$ of Eq.~(\ref{eq:omegaC_exact}). Since $\omega_C(t)$ is periodic with period $T=2\pi/\omega_{\mathrm m}$, its Fourier series contains only a constant and components at integer multiples of $\omega_{\mathrm m}$, and we evaluate numerically $\Delta\omega_{\mathrm{DC}}=\tfrac1T\int_0^T(\omega_C(t)-\omega_C^0)\,\mathrm dt$ and $\Delta\omega_1=\tfrac2T\int_0^T\omega_C(t)\,s(t)\,\mathrm dt$.

The simulated spectra combine these effects. We measure the optical detuning $\delta$ from $\omega_C^0$, place the lines at $\delta=\Delta\omega_{\mathrm{DC}}+k\,\omega_{\mathrm m}$, weight them by $J_k^2(x)$ with $x=\Delta\omega_1/\omega_{\mathrm m}$, and neglect the harmonics at $2\omega_{\mathrm m}$ and above in the weights. Giving each line a Lorentzian profile of full width $\Gamma$, the fluorescence is
\begin{equation}
    I(\delta,\bar n) = A\sum_{|k|\le K}
    \frac{J_k^2(x)}{\sum_{|j|\le K} J_j^2(x)}\,
    \frac{1}{1 + \left[\dfrac{2\bigl(\delta - \Delta\omega_{\mathrm{DC}} - k\,\omega_{\mathrm m}\bigr)}{\Gamma}\right]^2}
    + I_{\mathrm{bg}} ,
    \label{eq:sideband_map}
\end{equation}
where $x$ and $\Delta\omega_{\mathrm{DC}}$ depend on $\bar n$, $A$ is the total line amplitude, $I_{\mathrm{bg}}$ is the background, and the sums are truncated at $|k|\le K$ (see the end of this section). All parameters used for the simulations are listed in Table~\ref{tab:sideband_params}.

\begin{table}[h!]
\centering
\begin{tabular}{llll}
\toprule
Symbol & Value & Units & Source / definition \\
\midrule
\multicolumn{4}{l}{\textbf{Primary inputs}}\\
\midrule
$\lambda_{\mathrm{SO}}^{g}/2\pi$       & $46$                  & GHz        & \cite{meesala2018strain} \\
$\lambda_{\mathrm{SO}}^{u}/2\pi$       & $255$                 & GHz        & \cite{meesala2018strain} \\
$d_{g}/2\pi$                          & $1.3\pm0.1$           & PHz/strain & \cite{meesala2018strain}, Eqs.~(8), (C2) \\
$d_{u}/2\pi$                          & $1.8\pm0.2$           & PHz/strain & \cite{meesala2018strain}, Eqs.~(8), (C2) \\
$f_{g}/2\pi$                          & $-1.7\pm0.1$          & PHz/strain & \cite{meesala2018strain}, Eqs.~(8), (C4)$^{\ddagger}$ \\
$f_{u}/2\pi$                          & $-3.4\pm0.3$          & PHz/strain & \cite{meesala2018strain}, Eqs.~(8), (C4)$^{\ddagger}$ \\
$g_{A_{1g}}/2\pi = (t_{\parallel,u}-t_{\parallel,g})/2\pi$ & $-1.7\pm0.1$ & PHz/strain & \cite{meesala2018strain}, Eqs.~(8), (C1)$^{\dagger}$ \\
$(t_{\perp,u}-t_{\perp,g})/2\pi$      & $+0.078\pm0.009$      & PHz/strain & \cite{meesala2018strain}, Eqs.~(8), (C3)$^{\dagger}$ \\
\midrule
\multicolumn{4}{l}{\textbf{Derived quantities}}\\
\midrule
$\epsilon_{E_{gx},\mathrm{AC}}^{g}/(2\pi\,\varepsilon_\parallel)$
                                      & $1.67$                & PHz/strain & $\tfrac13(2d_g-\sqrt2 f_g)/2\pi$ \\
$\epsilon_{E_{gx},\mathrm{AC}}^{u}/(2\pi\,\varepsilon_\parallel)$
                                      & $2.80$                & PHz/strain & $\tfrac13(2d_u-\sqrt2 f_u)/2\pi$ \\
$\epsilon_{E_{gx},\mathrm{DC}}^{u}/\epsilon_{E_{gx},\mathrm{DC}}^{g}$
                                      & $1.3846$              & --         & $d_u/d_g$ (assumed) \\
\bottomrule
\end{tabular}

\vspace{2pt}
\footnotesize
$^{\dagger}$ Axial approximation: we set $g_{A_{1g}}=t_{\parallel,u}-t_{\parallel,g}$ and drop the transverse term. For the $[001]$ drive, the transverse strain sum is twice the axial strain, so this term would reduce $|g_{A_{1g}}|$ by $\approx 9\%$.\\
$^{\ddagger}$ We use the $E_g$ strain modes of Eqs.~(2) and (B4) of Ref.~\cite{meesala2018strain} and diagonalize its Eq.~(1) directly.\\
\caption{Parameters used in the static $E_g$ strain and sideband model.
Primary inputs, including spin--orbit splittings and
susceptibilities $d,f,t_\parallel,t_\perp$ are taken from section IIIB and Appendix~C of  Meesala \textit{et al.}~\cite{meesala2018strain}. Derived quantities are computed from these. Since the model uses angular frequencies, all rates are listed as $X/2\pi$.}
\label{tab:sideband_params}
\end{table}

Figure~\ref{fig:carrier_drift} shows how the shift of the whole comb depends on the static strain. We evaluate $\Delta\omega_{\mathrm{DC}}$ at $x_0$, because the drive at which the carrier vanishes can be read off the spectrum without knowing the strain at the emitter. We describe the static strain by its magnitude $E_0=\sqrt{(\epsilon_{E_{gx},\mathrm{DC}}^{g})^2+(\epsilon_{E_{gy},\mathrm{DC}}^{g})^2}$ and consider $\epsilon_{E_{gx},\mathrm{DC}}^{g}\ge0$. Without static strain, the comb shifts by $2.2$\,GHz, and the shift stays positive up to $E_0\approx22$\,GHz for every ratio of the two strain components. If the transitions of an SiV shifts to negative detuning at $x_0$, we can conclude that its static strain is $E_0\gtrsim22$\,GHz. However, the shift alone does not determine the exact value of $E_0$, because it is not monotonic in $E_0$ and depends on the ratio of $\epsilon_{E_{gx},\mathrm{DC}}^{g}$ and $\epsilon_{E_{gy},\mathrm{DC}}^{g}$. At large $E_0$ the shift returns to zero. An SiV with a large static strain can therefore show almost no shift.

For the measurements in the main text, we fit Eq.~(\ref{eq:sideband_map}) to the whole 2D map in Fig.~4b of the main text, and in the same way to the map of each other acoustic mode. Every pixel, at all detunings and input powers, enters one unweighted least-squares fit. We measure $\delta$ from the C transition without drive. The lines in Fig.~4b do not bend noticeably with increasing input power, so we set $\Delta\omega_{\mathrm{DC}}=0$. We note that this choice is based on an observation made from the data and not from any assumption about the static strain. However, one can deduce some limited information about the static strain, as discussed below. We fix $\omega_{\mathrm m}$ to the drive frequency and $\Gamma$ to the linewidth measured without drive, and the modulation intensity follows $x=\beta\sqrt{P}$, with $P$ the input power, so each mode has three free parameters: $\beta$, $A$ and $I_{\mathrm{bg}}$.

The absence of a visible shift in Fig.~4b of the main text is consistent with a large static strain. Without static strain, the comb would shift by $1.4$\,GHz at $x_0$ for this acoustic mode, ten times the linewidth. A large static strain is also consistent with our choice of an SiV whose C transition is spectrally isolated from the main group of lines. We cannot determine the static strain of this SiV, because a wide range of $E_0$ is consistent with no visible shift.

As can be seen from Eq.~\ref{eq:D1}, due to the effects of $\Delta_m^{(1)}$, our fit returns a zero-point strain that is scaled from the case of zero static $E_g$ strain by an amount $\xi\equiv S_{A_{1g}}^{\mathrm{zpf,fit}}/S_{A_{1g}}^{\mathrm{zpf}}=|3\Delta\omega_1/(g_{A_{1g}}\varepsilon_\parallel)|$. To leading order in the drive, Eqs.~(\ref{eq:drive_proj}) and (\ref{eq:D1}) give
\begin{equation}
    \xi
    = \left|1 - \frac{2}{g_{A_{1g}}}\left[
    \frac{\epsilon_{E_{gx},\mathrm{DC}}^{u}\,(2d_u-\sqrt2 f_u)}{\Delta_u^{(0)}}
    - \frac{\epsilon_{E_{gx},\mathrm{DC}}^{g}\,(2d_g-\sqrt2 f_g)}{\Delta_g^{(0)}}\right]\right|.
    \label{eq:xi}
\end{equation}
Since the static strain of the measured SiV is unknown, we cannot correct for $\xi$. It therefore enters as a systematic uncertainty on the amplitude $C$ of the envelope fit (Eq.~(7) of the main text), together with the choice of susceptibilities and the lateral offset of the emitter from the mode axis, as described in the main text.

\medskip\noindent\textbf{Bessel function normalization.} The Bessel weights of a frequency-modulated comb satisfy $\sum_{k=-\infty}^{\infty}J_k^2(x)=1$ for all $x$: the modulation redistributes weight among the lines but conserves the total. In practice, we truncate the sum at $|k|\le K$ and renormalize by $\sum_{|j|\le K}J_j^2(x)$, which keeps the total line amplitude $A$ independent of $x$. This is valid provided $K\gtrsim x$. For the fits in the main text we take $K=7$ over the fitted range $x\leq 5$, for which the truncated tail is below $0.1\%$ of the comb weight and the renormalization does not affect the extracted parameters.

\section{Ringdown-based sideband modulation}
All of the results in the main text were obtained under continuous-wave driving of the acoustic modes. However, the same sideband spectroscopy can also be performed during ringdown, where the acoustic cavity is first rung up and then allowed to decay freely while the PLE intensity is recorded over a wide range of optical detunings. As the cavity rings down, the intracavity phonon amplitude – and hence the acoustic drive experienced by the SiV – decreases monotonically in time, so that a single trace scans the modulation strength continuously.

\begin{figure}[h!]
\centering
\includegraphics[width=0.75\textwidth]{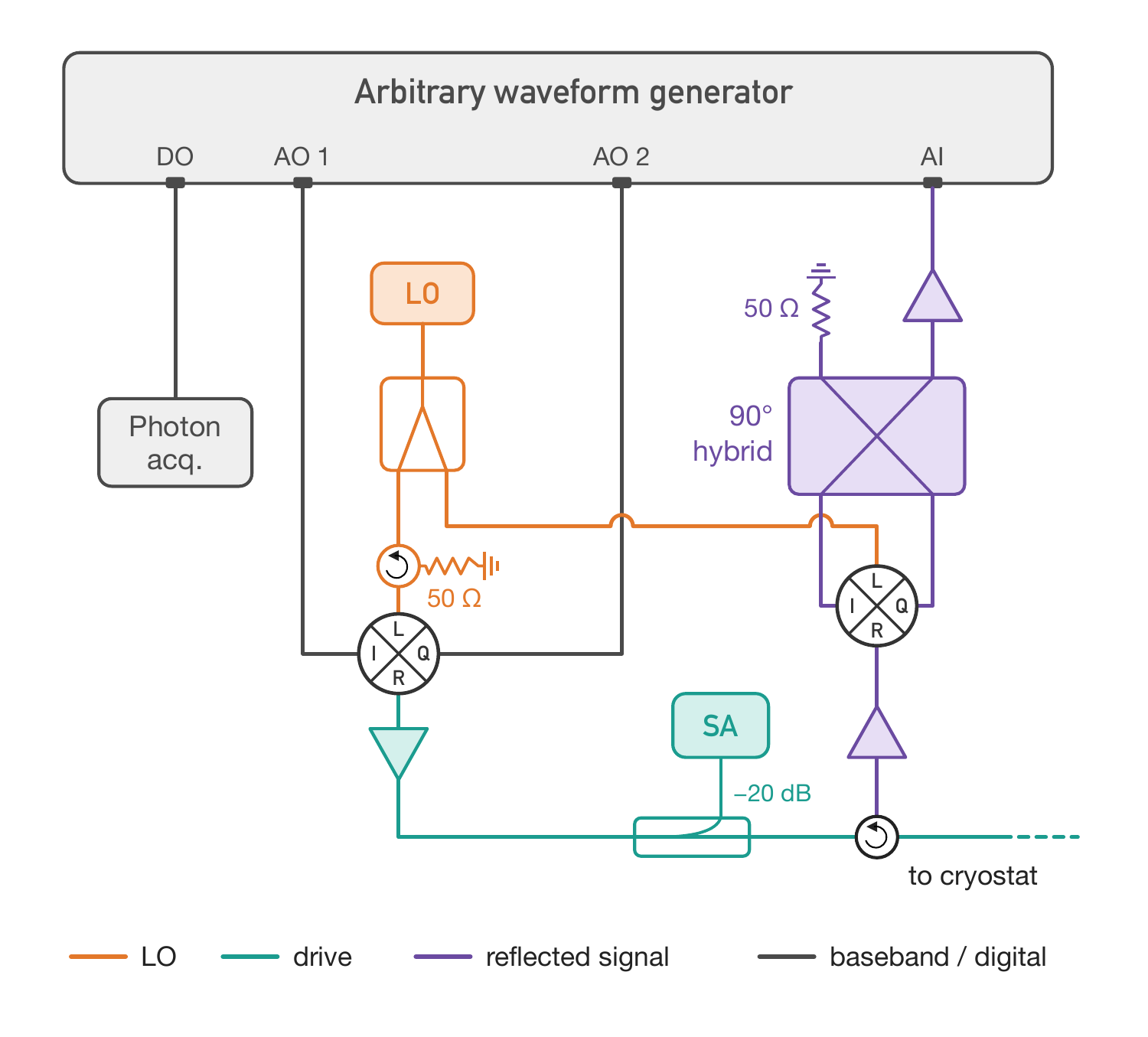}
\caption{\textbf{Heterodyne setup for ringdown-based sideband modulation measurements.} The arbitrary waveform generator (AWG) sweeps $I$ and $Q$ tones that are upconverted in an IQ mixer with an LO and sent into the cryostat to resonantly excite an acoustic mode of the HBAR. The AWG furthermore triggers a data acquisition card to record photon counts from the APD during ringdown. Before the probe signal is sent into the cryostat, a fraction is split off into a spectrum analyzer (SA) for mixer calibration and signal monitoring. The ringdown signal from the HBAR is downconverted with the LO's signal in an image rejection mixer setup consisting of an IQ mixer and a 90$^\circ$ hybrid coupler. The arbitrary waveform generator demodulates the signal that we convert to the intracavity phonon number during ringdown.}
\label{fig:heterodyne}
\end{figure}

We perform such a ringdown experiment using a microwave heterodyne setup. MHz-frequency tones from an arbitrary waveform generator (Quantum Machines, OPX, Fig. \ref{fig:heterodyne}) are upconverted with an IQ mixer and a GHz-local oscillator (LO) to create single-sideband pulses resonant with an HBAR mode. After the strain amplitude in the HBAR has reached a steady state under the drive, the microwave drive is turned off and the ringdown signal is measured. At the same time, the per-shot photon acquisition begins. Before performing ringdown-based sideband modulation measurements, we verified that the ringdown lifetime matches the value obtained from reflectometry.

\begin{figure}[h!]
\centering
\includegraphics[width=1\textwidth]{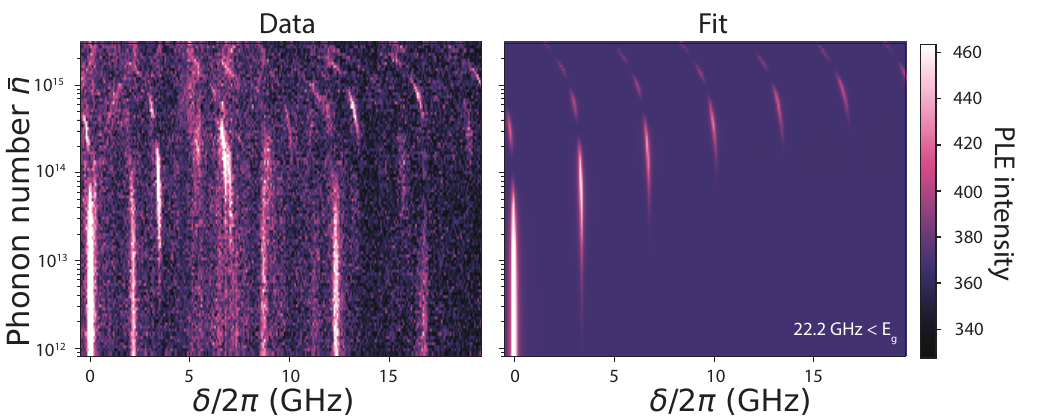}
\caption{\textbf{Sideband generation during acoustic mode ringdown.} The data shows an SiV's C transition and the relative spectral positions of its acoustic sidebands as a function of the intracavity phonon number. Two parasitic SiVs and their respective sidebands add spectral features, while the fit only shows the spectral features of the examined SiV and extracts bounds on the static strain it is exposed to.
}
\label{fig:sideband_rigdown_data_fit}
\end{figure}

We demonstrate this measurement scheme on a different SiV from the one in the main text ($\omega_{\mathrm{SiV,2}}/2\pi = 406.755836$\,THz), shown in Fig.~\ref{fig:sideband_rigdown_data_fit}. This SiV lies in a crowded part of the spectrum and two dimmer SiVs appear at $\delta/2\pi = 2.5$\,GHz and $12$\,GHz, and SiVs at negative detuning can enter the map through their higher-order sidebands. Since the acoustic mode modulates all of these emitters, the map is hard to interpret by eye. The fit only includes the examined SiV. We set $\delta=0$ at the C transition of the selected SiV without drive, such that its lines can only appear at $\delta=\Delta\omega_{\mathrm{DC}}+k\omega_{\mathrm m}$ with integer $k$. The other two SiVs are driven by the same acoustic mode, so their lines have the same spacing. However, neither offset is a multiple of $\omega_{\mathrm m}/2\pi=3.39$\,GHz. The fitted lines therefore cannot follow those of the other SiVs, which appear only in the data.

We fit Eq.~(\ref{eq:sideband_map}) to all pixels of the 2D map at once, as for the main-text data (Sec.~\ref{sec:static_strain}), with $\omega_{\mathrm m}$ and $\Gamma$ fixed. The phonon number decays as $\bar n(t)=\bar n_0 e^{-t/\tau}$, with the initial phonon number $\bar n_0$ obtained from the input power and the measured mode linewidths. The free parameters are $A$, $I_{\mathrm{bg}}$, and the values $x_{\mathrm{max}}$ and $\Delta\omega_{\mathrm{DC,max}}$ at the start of the ringdown. Because $x_{\mathrm{max}}$ is free, the uncertainty in $\bar n_0$ does not affect the fit.

The lower bound of $E_g > 22.2$ GHz agrees with Fig.~\ref{fig:carrier_drift}. At $x_0$, the comb of transitions is shifted by $\Delta\omega_{\mathrm{DC}}/2\pi=-0.097$ GHz, which is discussed in Sec. \ref{sec:static_strain}

\section{Spin-phonon coupling and cooperativity estimate}
\begin{table}[h!]
\centering
\begin{tabular}{llll}
\hline\hline
Symbol & Quantity & Value & Source \\
\hline
\multicolumn{4}{l}{\textbf{Resonator (dHBAR)}}\\
$\omega_{\mathrm m}/2\pi$    & mechanical frequency          & $3.53$~GHz           & this work \\
$Q$                          & quality factor                & $10^{7}$             & this work \\
$\kappa_{\mathrm m}/2\pi$    & total energy decay rate, $\omega_{\mathrm m}/(2\pi Q)$ & $\approx 350$~Hz & this work \\
$c_{11}$                     & elastic modulus               & $1051$~GPa           & \cite{migliori2008diamond} \\
$v$                          & longitudinal sound velocity   & $17{,}520$~m/s       & \cite{migliori2008diamond} \\
$L$                          & cavity length                 & $430$\textmu m      & this work \\
$\sigma_0$                   & rms width of the Gaussian amplitude at $3$~GHz & $42\mu$m & this work \\
$d$                          & implantation depth            & $1.58$\textmu m     & this work \\
$S_\parallel^{\mathrm{zpf,th}}$ & theoretical zero-point strain & $9.9\times10^{-13}$ & this work \\
$C$                          & measured/theoretical strain ratio & $0.66$           & this work \\
$S_\parallel^{\mathrm{zpf}}$ & fitted zero-point strain & $6.52\times10^{-13}$ & this work \\
\multicolumn{4}{l}{\textbf{SiV center}}\\
$\lambda_{\mathrm{SO}}^g$    & ground spin--orbit splitting  & $46$~GHz             & \cite{Hepp:2014} \\
$d_g$                        & ground $E_g$ susceptibility   & $1.3$~PHz/strain     & \cite{meesala2018strain} \\
$f_g$                        & ground $E_g$ shear susceptibility & $-1.7$~PHz/strain & \cite{meesala2018strain} \\
$\gamma_e/2\pi$              & electron gyromagnetic ratio (g-factor 2) & $28$~GHz/T & \cite{mohr2025codata} \\
$T_2$                        & spin coherence (dyn.\ decoupled) & $10$~ms           & \cite{sukachev2017silicon} \\
\multicolumn{4}{l}{\textbf{Derived}}\\
$B_x$                        & transverse operating field, $\approx\omega_{\mathrm m}/\gamma_e$ & $\approx 0.13$~T & this work \\
$d_{\mathrm{spin}}$          & effective spin--strain susceptibility & $\approx 200$~THz/strain & this work \\
$g_{\mathrm{s,m}}/2\pi$      & spin--phonon coupling         & $\approx 0.17$~kHz   & this work \\
$\mathcal{C}$                & cooperativity, $2g_{\mathrm{s,m}}^2T_2/\kappa_{\mathrm m}$ & $\approx 10$ & this work \\
\hline\hline
\end{tabular}
\caption{Parameters for the spin--phonon coupling estimate.}
\label{tab:params}
\end{table}

The SiV spin qubit is formed by the two states of the lower orbital branch of the ground-state manifold, corresponding to $\ket{e_{g-}\!\downarrow}$ and $\ket{e_{g+}\!\uparrow}$ at zero static strain and split by $\omega_{\mathrm s}$ in an applied magnetic field. A resonant, coherent exchange of quantum information between the phonon mode and spin qubit requires $\omega_{\mathrm s} = \omega_{\mathrm m}$ and the strong coupling condition, namely that $g_{\mathrm{s,m}}$ exceeds the phonon energy decay rate $\kappa_{\mathrm m}$ and the spin decoherence rate.

The phonon couples to the orbital degree of freedom through the $E_g$ strain
terms of Eq.~(1) of the main text. In the SiV frame, the relevant ground-state
component is~\cite{meesala2018strain}
\begin{equation}
    \epsilon_{E_{gx}}^{g} = d_g\,(\varepsilon_{xx}-\varepsilon_{yy}) + f_g\,\varepsilon_{zx}.
    \label{eq:Egx}
\end{equation}
At zero strain and with the field along the SiV axis, the two qubit states differ in both orbital and spin, so the phonon cannot drive the qubit transition. A transverse magnetic field $B_x$ mixes the spin part of the states,
\begin{equation}
    \ket{e_{g-}\!\downarrow}' \approx \ket{e_{g-}\!\downarrow}
    + \frac{\gamma_e B_x}{\lambda_{\mathrm{SO}}^g}\,\ket{e_{g-}\!\uparrow},
    \label{eq:mixing}
\end{equation}
allowing a phonon to drive the qubit transition with the effective spin--strain susceptibility
\begin{equation}
    d_{\mathrm{spin}}
    = \frac{2\gamma_e B_x}{\lambda_{\mathrm{SO}}^g}\, d_g .
    \label{eq:dspin}
\end{equation}
The mixing is set by the ratio of the transverse Zeeman energy to the ground state spin--orbit splitting. The qubit splitting is set mainly by the axial field component, $\omega_{\mathrm s} \approx \gamma_e B_z$. For a field tilted by $\sim45^\circ$ from the SiV axis, resonance with the phonon gives $B_x \approx B_z \approx \omega_{\mathrm m}/\gamma_e \approx 0.13$~T. Then $\gamma_e B_x \ll \lambda_{\mathrm{SO}}^g$ and $d_{\mathrm{spin}} \approx 200$~THz/strain.

For the longitudinal $[001]$ drive, both $d_g$ and $f_g$ contribute to the $E_g$ strain energy as seen in Eq.~(\ref{eq:drive_proj}). The vacuum coupling is set by the zero-point strain $S_\parallel^{\mathrm{zpf}}$ given in the main text. The spin-phonon coupling is therefore
\begin{equation}
    g_{\mathrm{s,m}}
    = \frac{2\gamma_e B_x}{\lambda_{\mathrm{SO}}^g}\,
      \frac{2d_g-\sqrt2 f_g}{3}\,
      S_\parallel^{\mathrm{zpf}}
    \approx 2\pi \times 0.17~\mathrm{kHz},
    \label{eq:gsph}
\end{equation}
about $0.47\,\kappa_{\mathrm{m}}$. The cooperativity compares $g_{\mathrm{s,m}}$ with the coherence decay rates of the two systems, $\mathcal{C}=g_{\mathrm{s,m}}^2/(\Gamma_{\mathrm m}\Gamma_{\mathrm s})$. For the phonon mode, $\Gamma_{\mathrm m}=\kappa_{\mathrm m}/2$, with $\kappa_{\mathrm m}$ the total energy decay rate ($\approx\kappa_{\mathrm{int}}$ for our under-coupled modes). For the spin, $\Gamma_{\mathrm s}=1/T_2$ and gives
\begin{equation}
    \mathcal{C}
    = \frac{2\, g_{\mathrm{s,m}}^{2}\,T_2}{\kappa_{\mathrm{m}}}
    \approx 10.
    \label{eq:coop}
\end{equation}
This value is above unity, thanks to the long spin coherence, but our system does not yet satisfy the strong coupling condition. Since the sidebands measure the product of susceptibility and strain, and $g_{\mathrm{s,m}}$ scales with the same susceptibilities, this estimate is the same for the susceptibilities of Ref.~\cite{meesala2018strain} and Ref.~\cite{huang2026dissipation}. However, this is an order-of-magnitude estimate, since $g_{\mathrm{s,m}}$ depends on the magnetic field orientation through $B_x$.

Table~\ref{tab:params} summarizes the values extracted in this work together with those used to estimate the cooperativity.

\end{document}